\documentclass[aps, prl, twocolumn, superscriptaddress, longbibliography, nofootinbib, nobibnotes]{revtex4-2}
\usepackage{bm}
\usepackage{bbold}
\usepackage{mathtools}
\usepackage{amssymb}
\usepackage{xcolor}
\usepackage{multibib}

\usepackage{hyperref}
\hypersetup{
 breaklinks=true,
 pdfnewwindow=true,
 colorlinks=true,
 linkcolor=magenta,
 citecolor=cyan,
 filecolor=blue,
 urlcolor=blue
}

\newtheorem{theorem}{Theorem}
\newtheorem{lemma}{Lemma}
\newtheorem{proposition}{Proposition}

\begin{document}

\title{Can quantum systems thermalize by locally dissipating energy?}
\author{Milton Aguilar}
\email{maguilar@itp1.uni-stuttgart.de}
\affiliation{Institute for Theoretical Physics I, University of Stuttgart, D-70550 Stuttgart, Germany}

\begin{abstract}
    Generically, no. While macroscopic bodies thermalize simply by exchanging energy across their boundary, we prove that strictly local dissipation, positive dynamics, and exact global thermalization are incompatible for almost all interacting quantum systems. For arbitrary time-dependent linear dissipators, whether Markovian or not, thermalization is impossible if the region locally dissipating energy is no larger than the bulk, and fails at any size if the local evolution stays positive. When energy is dissipated by a region larger than the bulk, however, we construct a non-positive local dissipator driving every state to the Gibbs state. Our results give a resolution to the local-versus-global master equation debate and set sharp limits on dissipative thermal-state preparation.
\end{abstract}

\maketitle

\paragraph{\textbf{Introduction.}} A central premise of macroscopic thermodynamics is that thermal equilibrium is reached through local interactions. When a body is placed in contact with a thermal reservoir, energy exchange occurs only across their shared boundary, yet the entire bulk eventually relaxes to the canonical Gibbs state~\cite{Callen1985}. 
In quantum thermodynamics, however, this intuitive picture runs into a sharp tension. 
When the dissipative terms in the effective evolution of the system act strictly on the boundary, the system generically fails to thermalize and instead relaxes to a nonequilibrium steady state, as observed in boundary-driven systems~\cite{Landi2022, Carlen2025} or in many-body systems subject to localized dissipative impurities~\cite{Barontini2013, Labouvie2016, Froml2019, Tonielli2019, Dutta2020}.
Standard microscopic derivations of master equations avoid this outcome by sacrificing locality~\cite{Spohn1978, Breuer2007, Rivas2012}. Indeed, tracing out a locally coupled bath inevitably dresses the boundary interaction into an effective global dissipator acting on the entire system. 
This discrepancy has fueled a long-standing debate between global and local master equations~\cite{Levy2014, Hofer2017, Chiara2018, Cattaneo2019, Farina2020, Hewgill2021, Konopik2022, Tabanerabravo2023, Tabanerabravo2026}, raising a fundamental question: is the failure to thermalize under local dissipation merely an artifact of standard approximations, or a deeper structural impossibility?

Beyond its theoretical significance, this question has direct consequences for quantum information processing and dissipative state engineering. 
Canonical Gibbs states are essential for understanding the equilibrium properties of quantum matter, and serve as a critical resource in quantum simulation, optimization, and sampling~\cite{Abbas2024, Dalzell2025}, driving intense efforts to prepare them efficiently~\cite{Poulin2009, Bilgin2010, Temme2011, Motta2020, Chen2025}. In practice, coupling engineered reservoirs to every individual degree of freedom is experimentally prohibitive. Therefore, cooling and stabilization schemes routinely rely on acting on a small subsystem to affect the otherwise isolated bulk. Examples include coolant ions or spins in sympathetic cooling~\cite{Burgarth2007, Bermudez2013, Raghunandan2020}, a single cavity or lattice site in photonic and circuit architectures~\cite{Kastoryano2011, Shankar2013, Ma2019}, a single central spin polarizing a nuclear bath~\cite{Schwartz2018}, or designated refrigerant qubits in algorithmic cooling~\cite{Schulman2005}. While recent algorithms achieve efficient thermal simulation by engineering quasi-local operators distributed across the entire system~\cite{Rouze2026, Zhan2026}, whether strictly local dissipation confined to a proper subsystem can stabilize a global thermal state remains an open problem.

Here we resolve this issue by proving that strictly local dissipation, positive dynamics, and exact global thermal equilibrium are fundamentally incompatible in generic interacting quantum systems.
We analyze arbitrary time-dependent linear dissipators without approximations, and establish a set of no-go theorems that hold for almost all Hamiltonians (outside a nowhere-dense, measure-zero set).
First, we show that whenever operator correlations across the boundary-bulk interface in the thermal state are maximal, thermalization is impossible for any local dissipator if the boundary dissipating energy is no larger than the bulk.
Second, even if the dissipated region is larger than the bulk, no local generator producing a physically realizable dynamical map, can ever thermalize a system in the absence of locally conserved quantities. 
Finally, we prove this obstruction stems directly from the positivity of quantum dynamics by explicitly constructing a non-positive dissipator that exponentially drives every initial state to the global thermal state when acting on the larger subsystem.

\paragraph{\textbf{Setup.}} We consider finite-dimensional quantum systems whose states $\rho_{t}$ evolve in time as
\begin{equation}
    \dot{\rho}_{t} = - \mathrm{i} [H , \rho_{t}] + \mathcal{D} (\rho_{t}),
    \label{eq:dynamics}
\end{equation}
where $H$ is the Hamiltonian and $\mathcal{D}$ is an arbitrary, possibly time-dependent, linear dissipator (not necessarily of Lindblad form). For notational clarity, we omit writing the time dependence of $\mathcal{D}$ explicitly. 
We are interested in the cases in which there exists a bipartition $A\text{-}B$ of the total Hilbert space, $\mathcal{H} = \mathcal{H}_{A} \otimes \mathcal{H}_{B}$, such that the dissipator $\mathcal{D}$ acts only locally on subsystem $A$, and the Hamiltonian $H$ is interacting. That is,
\begin{equation}
    \mathcal{D} = \mathcal{D}_{A} \otimes \mathcal{I}_{B},
\end{equation}
with $\mathcal{I}_{B}$ the identity map on subsystem $B$, and $H$ cannot be written in the form $X_{A} \otimes \mathbb{1}_{B} + \mathbb{1}_{A} \otimes X_{B}$ for some operators $X_{A}$ and $X_{B}$. We further demand $d_{A} \coloneq \text{dim} (\mathcal{H}_{A}) \geq 2$ and $d_{B} \coloneq \text{dim} (\mathcal{H}_{B}) \geq 2$, so neither of the subsystems is the whole system. We must emphasize that this bipartition of the Hilbert space does not imply the system is composed of only two physical constituents. Both $A$ and $B$ can be arbitrarily large composite subsystems.

We say the system can \textit{thermalize} if the global Gibbs state at inverse temperature $\beta \in \mathbb{R} \setminus \{0\}$,
\begin{equation}
	\rho^{\mathrm{th}} \coloneq \frac{e^{- \beta H}}{\operatorname{tr} \big( e^{- \beta H} \big)},
	\label{eq:thermalstate}
\end{equation}
is a stationary state of Eq.~\eqref{eq:dynamics} at all times ($\mathcal{D}_{A} \otimes \mathcal{I}_{B} (\rho^{\mathrm{th}}) = 0$ for all $t \geq t_{0}$) and attracts every initial state asymptotically ($\lim_{t\to\infty}\rho_{t} = \rho^{\mathrm{th}}$). A crucial property of thermal equilibrium is that macroscopic observables lose all memory of the microscopic initial state of the system. Therefore, the dynamics must reliably drive any initial state to $\rho^{\mathrm{th}}$, which, in particular, requires $\rho^{\mathrm{th}}$ to be the unique steady state of Eq.~\eqref{eq:dynamics}. While our no-go theorems (Thms.~\ref{th:impossible}-\ref{th:ptp}) below rule out even the weaker uniqueness condition, our constructive result (Thm.~\ref{th:nonpositive}) achieves exponential convergence to $\rho^{\mathrm{th}}$.

\paragraph{\textbf{Main results.}} We begin by stating our most important and general result for generic interacting quantum systems, with the proofs relegated to the Supplemental Material (SM):
\begin{theorem}[Generic incompatibility]
    Except for a subset of Hamiltonians forming a proper real-analytic subvariety $\mathcal{V}$ in the space of Hermitian matrices:
    \begin{itemize}
        \item If $d_{A} \leq d_{B}$, the system cannot thermalize for any $\mathcal{D}_{A}$.
        \item If $\mathcal{D}_{A}$ is the generator of a positive and trace-preserving integrated map, the system cannot thermalize for any $d_{A}, d_{B} \geq 2$.
        \item If $d_{A} \! > \! d_{B}$, there exists a time-independent Hermiticity-preserving and trace-annihilating, albeit non-positive $\mathcal{D}_{A}$ such that the system thermalizes exponentially.
    \end{itemize}
    Importantly, the subvariety $\mathcal{V}$ is closed with empty interior (it is nowhere dense), has $d_{A}^{2} d_{B}^{2}$-dimensional Lebesgue measure zero, and real dimension at most $d_{A}^{2} d_{B}^{2} - 1$.
    \label{th:generic}
\end{theorem}
Theorem \ref{th:generic} delineates the limits of local thermalization. In generic interacting systems, exact thermalization via a local reservoir generating a positive dynamics is strictly impossible, regardless of how large the dissipated subsystem is. Even acting on $N-1$ constituents of an $N$-body system while leaving only a single one of them untouched cannot stabilize $\rho^{\mathrm{th}}$. Thermalization from a local generator is only (at least mathematically) possible when the dissipated region exceeds half the system size ($d_{A} > d_{B}$) and positivity is sacrificed. 

The exceptional set $\mathcal{V}$ is analogous to a thin lower-dimensional surface inside the space of Hamiltonians. A randomly chosen interacting model misses $\mathcal{V}$ with probability one, and any fine-tuned Hamiltonian inside $\mathcal{V}$ escapes it under arbitrarily small generic disorder or calibration errors~\cite{Hauke2012, Shem2021, Flannigan2022}, whereas any Hamiltonian outside $\mathcal{V}$ retains its behavior under all sufficiently small perturbations. This real-analytic structure has two further important physical consequences. First, tuning any analytic control parameter $\lambda$ in $H(\lambda)$ (or varying the inverse temperature $\beta$ for a fixed Hamiltonian) either keeps the system trapped in $\mathcal{V}$ identically or hits $\mathcal{V}$ only at isolated points. And second, within any physically constrained family of models (such as $k$-local lattice Hamiltonians), either the constraints themselves force every model into $\mathcal{V}$, or the exceptional models remain vanishingly rare within that family. In what follows, we unpack the physical and mathematical mechanisms behind each of these three regimes in Thms.~\ref{th:impossible}-\ref{th:nonpositive}. Beyond clarifying why Thm.~\ref{th:generic} holds, these results provide explicit deterministic criteria that apply to any specific Hamiltonian (including structured models inside $\mathcal{V}$).

To understand the first regime of Thm.~\ref{th:generic} ($d_{A} \leq d_{B}$), we connect the bipartite correlation structure of $\rho^{\textrm{th}}$ to the action of $\mathcal{D}_{A}$ via the operator-Schmidt decomposition~\cite{Nielsen2003, Tyson2003}. Any density matrix admits an expansion along the bipartition $A\text{-}B$ as $\rho = \sum_{k = 1}^{r_{AB}} \lambda_{k} A_{k} \otimes B_{k}$, where $\lambda_{k} > 0$ are the unique singular values, and $\{A_{k}\}_{k}$ and $\{B_{k}\}_{k}$ can be chosen as Hilbert–Schmidt orthonormal Hermitian operators. The number of nonzero terms, $1 \leq r_{AB} \leq \min\{d_{A}^{2}, d_{B}^{2}\}$, is the operator Schmidt rank of $\rho$, and quantifies total bipartite correlations~\cite{Dakic2010, Cariello2014, Cariello2025}: $r_{AB}=1$ if and only if $\rho = \rho_A \otimes \rho_B$. Because a non-trivial interaction generates correlations across the $A\text{-}B$ interface (increasing $r_{AB}$ of the global Gibbs state $\rho^{\text{th}}$ above 1 at finite temperature), we can use it to bridge the spatial structure of the thermal equilibrium state to local dissipation. The dimensionality barrier in the first bullet of Thm.~\ref{th:generic} then follows directly from the following observation:
\begin{theorem}[Dimensionality bottleneck]
	If $\rho^{\mathrm{th}}$ has maximum operator Schmidt rank and $d_{A} \leq d_{B}$, then the system cannot thermalize for any $\mathcal{D}_{A}$.
	\label{th:impossible}
\end{theorem}
Theorem~\ref{th:impossible} reflects a fundamental bottleneck between thermal correlations and local dissipative capacity, and the cause can be traced down to the dimension of the kernel of $\mathcal{D}_{A}$. 
If the dissipator $\mathcal{D}$ were global, acting on the whole Hilbert space, it would only need to annihilate the thermal state, $\mathcal{D} (\rho^{\mathrm{th}}) = 0$. This can be easily fulfilled by a $1$-dimensional kernel. 
In contrast, because $\mathcal{D}_{A}$ acts strictly locally, it must simultaneously annihilate $r_{AB}$ linearly independent operators, $\mathcal{D}_{A} (A_{k}) = 0$ for $k = 1, \dots, r_{AB}$. Thus, its kernel needs to be significantly larger than the kernel of a global dissipator. 
When $r_{AB}$ is maximal and $d_{A} \leq d_{B}$, we have $r_{AB} = d_{A}^{2}$, so $\ker (\mathcal{D}_{A})$ spans the entire operator space of subsystem $A$. This forces the dissipator to be identically zero, reducing the dynamics to unitary evolution where any state commuting with $H$ is stationary.
For an $N$-body system of identical constituents ($N = N_{A} + N_{B}$), thermalization therefore requires $N_{A} > N / 2$, immediately ruling out exact boundary-driven thermalization whenever the thermal state is maximally correlated.

It could happen, however, that $\rho^{\mathrm{th}}$ does not have maximum operator Schmidt rank. For example, interacting systems with structured Hamiltonians of the type  $H = X_{A} \otimes \mathbb{1}_{B} + \mathbb{1}_{A} \otimes X_{B} + X_{A} \otimes X_{B}$ with $X_{A}$ and $X_{B}$ arbitrary operators~\cite{Vandersypen2005, Strasberg2013, Blais2021}, satisfy $r_{AB} \leq \text{min} (d_{A} , d_{B}) < \text{min} (d_{A}^{2} , d_{B}^{2})$. In those cases, forcing $\rho^{\mathrm{th}}$ to be a steady state of Eq.~\eqref{eq:dynamics} can drag the identity on subsystem $A$ into $\ker (\mathcal{D}_{A})$:
\begin{theorem}[Unitality trap]
	Let $V_{A}$ be the subspace spanned by the local Schmidt operators of $\rho^{\textrm{th}}$, $V_{A} \coloneq \operatorname{span} \{ A_{1} , \dots , A_{r_{AB}} \}$. If $\mathbb{1}_{A} \in V_{A}$, then the system cannot thermalize.
    \label{th:unital}
\end{theorem}
Since $\mathcal{D}_A$ must annihilate the entire subspace $V_{A}$ to preserve $\rho^{\textrm{th}}$, $\mathbb{1}_{A} \in V_{A}$ forces $\mathcal{D}_{A} (\mathbb{1}_{A}) = 0$. Such a unital dissipator leaves the infinite-temperature state $\rho_{0} \coloneq \mathbb{1}_{A}/d_{A} \otimes \mathbb{1}_{B}/d_{B}$ invariant. As $\rho_{0}$ also commutes with $H$ and differs from $\rho^{\textrm{th}}$ (as $H$ is interacting and $\beta \neq 0$), it forms an unavoidable additional steady state. The dynamics cannot cool an infinite-temperature system down to finite temperature, thereby preventing thermalization. Theorem~\ref{th:unital}, in particular, rules out thermalization whenever the reduced state of subsystem $A$ is maximally mixed, $\operatorname{tr}_{B} (\rho^{\mathrm{th}}) = \mathbb{1}_{A} / d_{A}$.

Avoiding the dimensionality bottleneck of Thm.~\ref{th:impossible} and the unitality trap of Thm.~\ref{th:unital} still does not guarantee thermalization. The next theorem shows
that physical realizability of the map imposes a strong barrier, accounting for the second bullet of Thm.~\ref{th:generic}: 
\begin{theorem}[Positivity barrier]
	If subsystem $A$ possesses no non-trivial locally conserved quantities and $\mathcal{D}_{A}$ is the generator of a positive and trace-preserving integrated map $\Phi_{A} (t,t_{0}) \coloneq \mathcal{T}\exp\!\left[\int_{t_{0}}^{t} ds\,\mathcal{D}_{A}(s)\right]$ for all $t \geq t_0$, then the system cannot thermalize for any $d_{A}, d_{B} \geq 2$.	
	\label{th:ptp}
\end{theorem}
Possessing no non-trivial locally conserved quantities ($[X_{A} \otimes \mathbb{1}_{B}, H] = 0 \! \iff \! X_{A} = c\mathbb{1}_A$) physically means that the interaction couples every local degree of freedom of $A$ to $B$. No local observable or subsector of $A$ is dynamically isolated from the rest of the system. 
Importantly, Thm.~\ref{th:ptp} requires positivity only of the integrated dynamical map $\Phi_{A} (t,t_{0})$ for all $t \geq t_{0}$, not P-divisibility of intermediate propagators. It therefore rules out all physically realizable evolutions, including all Markovian (Lindblad and P-divisible) and time-dependent non-Markovian (P-indivisible) local generators $\mathcal{D}_{A}$ \cite{Wolf2008, Wolf2012}.
The obstruction arises from a geometric rigidity of positive dynamics.
As we prove in the SM, demanding that probabilities never turn negative constrains the invariant states of any local positive map to organize into decoupled blocks (built from unital Jordan algebras~\cite{Stormer1984}), each carrying a fixed local background state. Without local conserved quantities, however, $\rho^{\mathrm{th}} \propto e^{-\beta H}$ combines all degrees of freedom of $A$ into a single indivisible sector with no decoupled background left over. 
Forcing $\rho^{\mathrm{th}}$ to remain stationary therefore collapses the invariant structure into a single unital algebra containing $\mathbb{1}_A$. This, in turn, forces $\mathcal{D}_A$ to leave the infinite-temperature state $\rho_{0}$ invariant, trapping the system exactly as in Thm.~\ref{th:unital}. Interestingly, it is usually the presence of symmetries that hinders global thermalization by fragmenting the Hilbert space into disconnected sectors \cite{Sala2020, Moudgalya2022, Zhao2025}, while here the absence of local symmetries is what prevents $\rho^{\mathrm{th}}$ from matching the decoupled structure required by positive maps.

Theorem~\ref{th:ptp} provides a rigorous no-go resolution to the debate between local and global master equations. No local Lindblad master equation, regardless of how the reservoir or its jump operators are engineered, can ever stabilize the global thermal state of a generic interacting system. Thermalization requires the reservoir to induce transitions between the eigenstates of $H$ at rates satisfying the KMS detailed balance condition \cite{Davies1974, Alicki2007, Scandi2026}, while a strictly local positive and trace-preserving map has no access to the inter-subsystem interaction and, therefore, cannot resolve the required global Bohr frequencies. 

Our final result identifies positivity as the sole remaining obstruction to local thermalization. We now explicitly construct a non-positive local dissipator that exponentially drives every initial state to $\rho^{\mathrm{th}}$, explaining the third bullet of Thm.~\ref{th:generic}:
\begin{theorem}[Non-positive escape]
    Suppose $\mathbb{1}_{A} \notin V_{A}$ and choose any Hermitian operator $\sigma_{A} \in V_{A}$ with $\operatorname{tr}(\sigma_{A}) = 1$ and $\operatorname{tr}(\rho_{A}^{\mathrm{th}}\sigma_{A}) > 0$, where $\rho_{A}^{\mathrm{th}} \coloneq \operatorname{tr}_{B} (\rho^{\mathrm{th}})$. For $\gamma > 0$ and $\varepsilon > 0$, define the local dissipator
    \begin{equation}
        \mathcal{D}_{A}^{(\varepsilon)}(\bullet) \coloneq -\tilde{P}_{V_{A}^{\perp}} (\bullet) + \varepsilon\,\operatorname{tr}\!\big[P_{V_{A}^{\perp}}(\bullet)\big]\!\left(\sigma_{A} - \frac{u}{\| u \|_{2}^{2}}\right)
        \label{eq:localDiss}
    \end{equation}
    where $u \coloneq P_{V_{A}^{\perp}}(\mathbb{1}_{A})$, $P_{V_{A}}(\bullet) \coloneq \sum_{k=1}^{r_{AB}}\operatorname{tr}(A_{k} \bullet)A_{k}$, $P_{V_{A}^{\perp}}(\bullet) \coloneq \bullet - P_{V_{A}} (\bullet)$, and $\tilde{P}_{V_{A}^{\perp}} (\bullet) \coloneq P_{V_{A}^{\perp}}(\bullet) - \operatorname{tr}[P_{V_{A}^{\perp}}(\bullet)]\,u/\| u \|_{2}^{2}$ are the orthogonal projections onto $V_{A}$, $V_{A}^{\perp}$, and the traceless subspace of $V_{A}^{\perp}$, respectively. Consider the evolution
    \begin{equation}
        \dot{\rho}_{t} = -\mathrm{i} [H,\rho_t] + \gamma \mathcal{D}_{A}^{(\varepsilon)} \otimes \mathcal{I}_{B} (\rho_{t}).
        \label{eq:nonpositive_dynamical}
    \end{equation}
    Then:
    \begin{enumerate}
        \item For every $\varepsilon > 0$, $\mathcal{D}_{A}^{(\varepsilon)}$ is a time-independent, Hermiticity-preserving, and trace-annihilating dissipator with $\ker(\mathcal{D}_{A}^{(\varepsilon)}) = V_{A}$. Therefore, $\rho^{\mathrm{th}}$ is a steady state of Eq.~\eqref{eq:nonpositive_dynamical} for all $\gamma, \varepsilon > 0$.
        \item Let $\{H\}^{\prime} \coloneq \{X \in \mathcal{L}(\mathcal{H}) \, | \, [X,H] = 0\}$ be the commutant of $H$, and suppose that
        \begin{equation}
            \{H\}^{\prime} \cap \big((V_{A} + \mathbb{C} \mathbb{1}_{A}) \otimes \mathcal{L}(\mathcal{H}_B)\big) = \operatorname{span} \{\rho^{\mathrm{th}},\mathbb{1}\}
        \end{equation}
        and no nonzero operator $X \in (V_{A} + \mathbb{C} \mathbb{1}_{A}) \otimes \mathcal{L}(\mathcal{H}_B)$ satisfies $[H,X] = \omega X$ for any $\omega \neq 0$. Then, for any fixed $\gamma > 0$, there exists $\varepsilon_{0} > 0$ such that for all $\varepsilon \in (0,\varepsilon_{0})$, the system thermalizes exponentially for every initial state: $\lim_{t\to\infty}\rho_t = \rho^{\mathrm{th}}$.
    \end{enumerate}
    \label{th:nonpositive}
\end{theorem}
Theorem~\ref{th:nonpositive} exploits the spare local capacity available when $d_{A} > d_{B}$. Once the dissipated region is larger than the bulk, $V_A$ can no longer fill the operator space of $A$, leaving an unused complement $V_{A}^{\perp}$ where a local dissipator can act without disturbing $\rho^{\mathrm{th}}$. 
The local dissipator in Eq.~\eqref{eq:localDiss} then operates as a two-stage targeted filter.
First, the projection $-\tilde{P}_{V_{A}^{\perp}}$ damps all traceless local fluctuations in $V_{A}^{\perp}$ while leaving $V_{A}$ and the trace-carrying direction $u$ (the
component of $\mathbb{1}_A$ outside $V_A$) untouched. 
Condition~II ensures that no additional steady state or persistent oscillation hides inside this undamped subspace, using the Hamiltonian to continuously rotate every perturbation outside $\mathrm{span}\{\rho^{\mathrm{th}}, \mathbb{1} \}$ into the damped sector. 
And second, a small $\epsilon > 0$ breaks the remaining degeneracy between
$\rho^{\mathrm{th}}$ and $\rho_{0}$. Because $\mathbb{1}_A \notin V_A$, the $\epsilon$-term siphons probability weight out of the direction $u$ and injects it back into $V_{A}$ via $\sigma_{A}$, conserving total probability while expelling $\rho_{0}$ as a
steady state.

We prove in the SM that the hypotheses of Thms.~\ref{th:impossible}, \ref{th:ptp}, and \ref{th:nonpositive} are governed by non-vanishing real-analytic conditions on the Hamiltonian $H$. Therefore, they hold simultaneously outside the proper real-analytic subvariety $\mathcal{V}$, yielding Thm.~\ref{th:generic}.

\paragraph{\textbf{Discussion.}} Our results establish a fundamental constraint in quantum thermodynamics: strictly local dissipation, positive dynamics, and exact global thermal equilibrium cannot coexist in generic interacting systems. By proving that this incompatibility holds for all time-dependent local generators, without relying on any approximations, we provide a resolution to the debate between local and global master equations.

Essentially, the obstruction arises because interactions delocalize the energy eigenstates of a system, imprinting finite spatial correlations between boundary and bulk into the global Gibbs state~\cite{Talkner2022}. This highlights a contrast with classical statistical mechanics, where observables commute and the canonical distribution factorizes cleanly as $e^{-\beta H} = e^{-\beta T_A(p_A)}\,e^{-\beta[T_B(p_B) + V(q_A, q_B)]}$, with $T$ he kinetic energy and $V$ the interaction potential.
A strictly local Fokker--Planck dissipator acting solely on boundary momenta $p_A$ can therefore leave the exact global Gibbs distribution invariant and, through Hamiltonian mixing, drive the entire system to equilibrium without any access to the interaction~\cite{Eckmann1999, Bellet2006}. 
In quantum mechanics, non-commutativity destroys this factorization, correlating all boundary degrees of freedom with the bulk in $\rho^{\mathrm{th}}$. The nonlocal dressing appearing in microscopic derivations of quantum master equations is therefore not merely a byproduct of approximations, but a structural necessity. Any effective description that enforces strict locality at the level of a positive generator inevitably drives an interacting system away from $\rho^{\mathrm{th}}$.

The operator-Schmidt framework also explains why macroscopic intuition and approximate local thermalization remain valid in practice. Even when $\rho^{\mathrm{th}}$ retains maximal operator Schmidt rank, its subleading singular values $\lambda_{k}$ become perturbatively small whenever boundary–bulk correlations are weak, such as at weak inter-subsystem coupling \cite{Davies1974, Trushechkin2021} or high temperature \cite{Znidaric2008, Molnar2015, Alhambra2023}. Strictly local positive generators can therefore approach $\rho^{\mathrm{th}}$ arbitrarily closely in weakly correlated regimes. Additionally, macroscopic thermodynamics demands only approximate local equilibration of bulk observables rather than exact global fidelity with $\rho^{\mathrm{th}}$. In large systems with short-range interactions, the surface-to-volume ratio vanishes and the boundary--bulk coupling becomes negligible relative to the bulk energy~\cite{Capel2025, Reible2026}. By contrast, in finite-size quantum devices and in Gibbs-state preparation, where exact global stabilization is the target, finite boundary--bulk correlations erect an unavoidable barrier. 

For quantum information processing and Gibbs-state preparation, our theorems justify the quasi-local designs employed in recent algorithms~\cite{Rouze2026, Zhan2026}, and, at the same time, highlight two possible pathways to circumvent these constraints in engineered settings. Namely, tailoring Hamiltonians with specific local symmetries that match the Jordan-algebra block structure imposed by positive quantum maps (evading Thm.~\ref{th:ptp}) or leveraging effective non-positive dynamics (like the one constructed in Thm.~\ref{th:nonpositive}). Although a non-positive generator cannot be implemented by a single reservoir, every short-time step of the map generated by Eq.~\eqref{eq:localDiss} decomposes as a weighted difference of two physical channels on $A$~\cite{Jiang2021, Rossini2023}. This allows one to reconstruct exact thermal averages using only physical local operations on $A$, by randomly applying these channels in short steps and post-processing the measurement outcomes, trading nonlocal dissipative couplings for a sampling overhead~\cite{Regula2021}. 

\medskip

\let\oldaddtocontents\addtocontents
\renewcommand{\addtocontents}[2]{}

\begin{acknowledgments}
	The author would like to thank J.\ M.\ R.\ Parrondo for introducing him to the problem of thermalization with local dissipators, and E.\ Lutz and F.\ Schmolke for helpful comments.

    \medskip
	
	AI Disclosure: Google Gemini was consulted for aid in the proofs in the sections ``Fixed-point set of a PTP map" and ``Witness Hamiltonian" in the SM.
\end{acknowledgments}

\clearpage
\widetext
\begin{center}
\textbf{\large Supplemental Material: Can quantum systems thermalize by locally dissipating energy?}
\end{center}
\setcounter{equation}{0}
\setcounter{figure}{0}
\setcounter{theorem}{0}
\setcounter{corollary}{0}
\setcounter{table}{0}
\setcounter{page}{1}
\setcounter{secnumdepth}{4}
\makeatletter

\renewcommand{\citenumfont}[1]{S#1}

\appendix

\let\addtocontents\oldaddtocontents

\tableofcontents

\section{Theorem 2}

\subsection{Operator Schmidt rank}

Let us consider a bipartition of the Hilbert space as $\mathcal{H} = \mathcal{H}_{A} \otimes \mathcal{H}_{B}$. The dimension of the respective factors will be called $d_{i} \coloneq \text{dim} (\mathcal{H}_{i})$, $i = A, B$. The space of linear operators acting on $\mathcal{H}_{i}$ is $\mathcal{L} (\mathcal{H}_{i})$, and its dimension is $d_{i}^{2}$. 

Let $\{ A_{i} \}_{i=1}^{d_{A}^{2}}$ and $\{ B_{j}\}_{j = 1}^{d_{B}^{2}}$ be orthonormal Hermitian bases of operators under the Hilbert-Schmidt product for $\mathcal{L} (\mathcal{H}_{A})$ and $\mathcal{L} (\mathcal{H}_{B})$, respectively. Any global state $\rho$ can be written as
\begin{equation}
	\rho = \sum_{i,j} r_{ij} A_{i} \otimes B_{j},
	\label{eqa:rhoDecomp}
\end{equation}
where the coefficients are $r_{ij} = \operatorname{tr}( \rho A_{i} \otimes B_{j})$. Interpreting $r_{ij}$ as a real matrix of dimensions $d_{A}^{2} \times d_{B}^{2}$, its singular value decomposition reads
\begin{equation}
	r_{ij} = \sum_{k = 1}^{r_{AB}} u_{ik} \lambda_{k} v_{kj}^{T},
\end{equation}
where $u_{ik}$ and $v_{kj}$ are real orthogonal matrices of dimensions $d_{A}^{2} \times d_{A}^{2}$ and $d_{B}^{2} \times d_{B}^{2}$, and $\lambda_{k} > 0$. The number $1 \leq r_{AB} \leq \text{min} (d_{A}^{2} , d_{B}^{2})$ is known as the operator Schmidt rank of $\rho$. It is unique, and does not depend on the particular choice of bases used for Eq.~\eqref{eqa:rhoDecomp}. It indicates the minimum number of simple tensor products necessary to decompose $\rho$ along the bipartition $\mathcal{H}_{A} \otimes \mathcal{H}_{B}$. We can therefore write
\begin{equation}
    \rho = \sum_{k = 1}^{r_{AB}} \lambda_{k} \tilde{A}_{k} \otimes \tilde{B}_{k},
    \label{eqa:rhoSchmidt}
\end{equation}
where $\tilde{A}_{k} = \sum_{i} u_{ik}A_{i}$ and $\tilde{B}_{k} = \sum_{j} v_{kj}^{T} B_{j}$ are orthonormal sets.

The operator Schmidt rank of a mixed state $\rho$ is the generalization of the Schmidt rank of a pure state to operators. However, while the Schmidt rank is a precise witness of entanglement for pure states ($\lvert \psi \rangle$ is separable if and only if its Schmidt rank is $1$), $r_{AB}$ quantifies total bipartite correlations: $r_{AB}=1$ if and only if $\rho = \rho_A \otimes \rho_B$. Furthermore, any zero-discord state satisfies $r_{AB} \leq d_{A}$~\cite{Dakic2010}, and if $r_{AB} = 2$, or $r_{AB} = 3$ and $d_{A} = 2$, the state is separable~\cite{Cariello2014, Cariello2025}. 

\subsubsection{Operator Schmidt rank of the thermal state}

Here we will study the operator Schmidt rank $r_{AB}$ of the thermal state
\begin{equation}
	\rho^{\mathrm{th}} \coloneq e^{- \beta H} / \operatorname{tr} (e^{- \beta H}).
	\label{eqa:rhoThermal}
\end{equation}
At infinite temperature, or $\beta = 0$, the thermal state is the maximally mixed one, $\rho^{\mathrm{th}} = \mathbb{1}_{A} / d_{A} \otimes \mathbb{1}_{B} / d_{B}$ so, trivially, $r_{AB} = 1$. We will first show that, for finite $\beta$ and an interacting Hamiltonian $r_{AB} \geq 2$. Let us assume that is not the case. Therefore, $e^{- \beta H} = O_{A} \otimes O_{B}$ for some positive-definite operators $O_{A}$ and $O_{B}$. We can thus invert the relation and use the additive property of the matrix logarithm to write $H = [- \text{ln} (O_{A}) / \beta] \otimes \mathbb{1}_{B} + \mathbb{1}_{A} \otimes [- \text{ln} (O_{B}) / \beta]$. But this would force the interaction term $H_{AB}$ to be of the form $X_{A} \otimes \mathbb{1}_{B} + \mathbb{1}_{A} \otimes X_{B}$, which is in contradiction with our original hypothesis. So, we must have $r_{AB} \geq 2$. 

\subsection{Kernel of a local dissipator}

Here we will study the kernel of $\mathcal{D}_{A} (t)$, where we will write the time dependency explicitly. Let us suppose $\rho^{\mathrm{th}}$ is a steady state of 
\begin{equation}
    \dot{\rho}_{t} = - \mathrm{i} [H , \rho_{t}] + \mathcal{D} (t) (\rho_{t}).
    \label{eqa:ABdynamics}
\end{equation}
Since $[H, \rho^{\mathrm{th}}] = 0$, this implies $\mathcal{D} (t) (\rho^{\mathrm{th}}) = 0$ at every instant $t$. Using the decomposition in Eq.~\eqref{eqa:rhoSchmidt} for $\rho^{\mathrm{th}}$ together with the fact that $\{ \tilde{B}_{k} \}_{k = 1}^{r_{AB}}$ is an orthonormal set,
\begin{equation}
	\mathcal{D}_{A} (t) (\tilde{A}_{k}) = 0 \quad \forall k = 1, \dots, r_{AB}, \quad \text{and} \quad \forall t
\end{equation}
where, from now on, $r_{AB}$ will refer to the operator Schmidt rank of $\rho^{\mathrm{th}}$. Let us call the set $\mathcal{A} = \{  \tilde{A}_{1} , \dots , \tilde{A}_{r_{AB}} \}$ and $V_{A} = \operatorname{span} \{ \mathcal{A} \}$ the subspace spanned by all the $\tilde{A}_{k}$ annihilated by $\mathcal{D}_{A} (t)$. Then,
\begin{equation}
	V_{A} \subseteq \ker [\mathcal{D}_{A} (t)] \quad \forall t
\end{equation}
Since $\text{dim} (V_{A}) = r_{AB} \geq 2$, this, in turn, implies
\begin{equation}
	\text{dim} \big[ \ker [\mathcal{D}_{A} (t)] \big] \geq r_{AB} \geq 2 \quad \forall t
\end{equation}
That is, the kernel of the local dissipator $\mathcal{D}_{A} (t)$ has to be large enough to be able to host all operators $\tilde{A}_{k}$ present in the operator Schmidt decomposition of the steady state. 

\subsection{Proof of Theorem 2}

\setcounter{theorem}{1}
\begin{theorem}[Dimensionality bottleneck]
	If $\rho^{\mathrm{th}}$ has maximum operator Schmidt rank and $d_{A} \leq d_{B}$, then the system cannot thermalize for any $\mathcal{D}_{A}$.
\end{theorem}

If $\rho^{\mathrm{th}}$ has maximum operator Schmidt rank and $d_{A} \leq d_{B}$, then $r_{AB} = d_{A}^{2}$. This would force $\text{dim} \big[ \ker [\mathcal{D}_{A} (t)] \big] \geq d_{A}^{2}$. Since $\text{dim} [\mathcal{L} (\mathcal{H}_{A})] = d_{A}^{2}$, the only operator $\mathcal{D}_{A} (t)$ satisfying both conditions is $\mathcal{D}_{A} (t) = \mathbb{0}$. Therefore, the dynamical equation reduces to the purely unitary evolution
\begin{equation}
	\dot{\rho}_{t} = - \mathrm{i} [H , \rho_{t}],
\end{equation}
for which any (normalized) eigenprojector of $H$ is a steady state, along with the maximally mixed one. Thus, uniqueness of the steady state is violated and the system cannot thermalize.

\section{Theorem 3}

\subsection{An interesting example}

Consider the Hamiltonian $H = X_{A} \otimes \mathbb{1}_{B} + \mathbb{1}_{A} \otimes X_{B} + X_{A} \otimes X_{B}$. Note that $H$ can be rewritten as $H = (\mathbb{1}_{A} + X_{A}) \otimes (\mathbb{1}_{B} + X_{B}) - \mathbb{1}_{A} \otimes \mathbb{1}_{B}$ and, therefore, the thermal state is
\begin{equation}
    e^{- \beta H} \propto \sum_{k = 0}^{\infty} \frac{(-\beta)^{k}}{k!} (\mathbb{1}_{A} + X_{A})^{k} \otimes (\mathbb{1}_{B} + X_{B})^{k}.
\end{equation}
Thus, the local operators in the operator Schmidt decomposition of $\rho^{\mathrm{th}}$ are polynomial functions of $X_{A}$ and $X_{B}$. The operator Schmidt rank of $\rho^{\mathrm{th}}$, $r_{AB}$, is then precisely the number of linearly independent operators in the sets $\{ (\mathbb{1}_{A} + X_{A})^{k} \}$ and $\{ (\mathbb{1}_{B} + X_{B})^{k} \}$ , which is bounded by the degree of the minimal polynomial of $X_{A}$ ($d_{A}$) and $X_{B}$ ($d_{B}$), respectively. We can then conclude that
\begin{equation}
    r_{AB} \leq \text{min} (d_{A} , d_{B}) < \text{min} (d_{A}^{2} , d_{B}^{2})
\end{equation}
and the thermal state can never reach maximum operator Schmidt rank, regardless of what $X_{A}$ and $X_{B}$ are.

\subsection{Proof of Theorem 3}

\setcounter{theorem}{2}
\begin{theorem}[Unitality trap]
	Let $V_{A}$ be the subspace spanned by the local Schmidt operators of $\rho^{\textrm{th}}$, $V_{A} \coloneq \operatorname{span} \{ A_{1} , \dots , A_{r_{AB}} \}$. If $\mathbb{1}_{A} \in V_{A}$, then the system cannot thermalize.
\end{theorem}

Before we start, let us note that the $A_{k}$ used in the main text, and the ones the theorem refers to, are actually the $\tilde{A}_{k}$ used here in the SM. 

Because $V_{A} \subseteq \ker [\mathcal{D}_{A} (t)]$, any linear combination of the elements of $\mathcal{A}$ is in the kernel of $\mathcal{D}_{A}$. Therefore, if $\mathbb{1}_{A} \in V_{A}$, then $\mathcal{D}_{A} (t) (\mathbb{1}_{A}) = 0$. Consider the global maximally mixed state $\rho_{0} \coloneq \mathbb{1}_{A} / d_{A} \otimes \mathbb{1}_{B} / d_{B}$. Since $\rho_{0}$ commutes with the Hamiltonian, $[H,\rho_{0}] = 0$, and it is annihilated by the dissipator, $\mathcal{D} (t) (\rho_{0}) = 0$, it is a steady state of the dynamics. But the Hamiltonian is interacting and $\beta \neq 0$, so $\rho^{\mathrm{th}}$ is distinct from the maximally mixed state. Consequently, there are at least two steady states and the system cannot thermalize.

Note that, since the $A_{k}$ are Hermitian and orthonormal under the Hilbert-Schmidt inner product,
\begin{equation}
    \mathbb{1}_{A} \in V_{A} \quad \Longleftrightarrow \quad \sum_{k = 1}^{r_{AB}} \operatorname{tr} (A_{k}) A_{k} = \mathbb{1}_{A} \quad \Longleftrightarrow \quad \sum_{k = 1}^{r_{AB}} \operatorname{tr} (A_{k})^{2} = d_{A.}
\end{equation}

\section{Theorem 4}
  
\subsection{Fixed-point set of a PTP map}

Let $\mathcal{D}_{A}(t)$ be the generator of the map
\begin{equation}
	\Phi_{A} (t, t_{0}) \coloneq \mathcal{T} \, \text{exp} \left[ \int_{t_{0}}^{t} ds \, \mathcal{D}_{A}(s) \right]
\end{equation}
such that $\Phi_{A}(t, t_{0})$ is positive and trace-preserving (PTP) for all $t \geq t_{0}$, and assume $\rho^{\text{th}} > 0$ is a steady state of the dynamics. Because $\mathcal{D}_{A}(t)(\tilde{A}_{k}) = 0$ holds for every $t$, expanding the Dyson series of the time-ordered exponential shows that $\Phi_{A}(t, t_{0})(\tilde{A}_{k}) = \tilde{A}_{k}$ for all $t \geq t_{0}$. Thus, if we define the fixed-point set of the map
\begin{equation}
	\mathcal{F}(\Phi_{A}(t, t_{0})) \coloneq \{X \in \mathcal{L}(\mathcal{H}_{A}) \, | \, \Phi_{A}(t, t_{0})(X) = X\},
\end{equation}
we find that $\mathcal{A} \subseteq \mathcal{F}(\Phi_{A}(t, t_{0}))$. In this section we will characterize the structure of $\mathcal{F}(\Phi_{A}(t, t_{0}))$. The end result is that, at every instant $t \geq t_{0}$ (up to unitary equivalence), there exists a decomposition of the Hilbert space $\mathcal{H}_{A} = \bigoplus_{n=1}^{N} \mathcal{H}_{L_{n}} \otimes \mathcal{H}_{R_{n}}$ such that
\begin{equation}
	\mathcal{F}(\Phi_{A}) \subseteq \bigoplus_{n=1}^{N} \mathcal{J}_{L_{n}} \otimes \sigma_{R_{n}},
	\label{eqa:structureFixedPointInit}
\end{equation}
where each $\mathcal{J}_{L_{n}} \subseteq \mathcal{L}(\mathcal{H}_{L_{n}})$ is a simple unital complex Jordan $\ast$-algebra with trivial commutant, $\mathcal{J}_{L_{n}}^{\prime} = \mathbb{C}\mathbb{1}_{L_{n}}$, and $\sigma_{R_{n}} > 0$ is a density matrix on $\mathcal{H}_{R_{n}}$.

Here, equality holds in Eq.~\eqref{eqa:structureFixedPointInit} unless a simple component of $\mathcal{F}(\Phi_{A})$ is of the two-sector type $\{(Y \otimes \sigma_{R_{m}}) \oplus (\tilde{\theta}(Y) \otimes \sigma_{R_{n}}) \, | \, Y \in \mathcal{J}_{L_{m}}\}$, where $\tilde{\theta} : \mathcal{J}_{L_{m}} \to \mathcal{J}_{L_{n}}$ is an invertible linear
bijection given by $\tilde{\theta}(Y) \coloneq (p_{n}/p_{m})\,\tau_{L_{n}}^{1/2}\theta(\tau_{L_{m}}^{-1/2} Y \tau_{L_{m}}^{-1/2})\tau_{L_{n}}^{1/2}$ (with $p_{n} > 0$ and positive-definite $\tau_{L_{n}} \in \mathcal{J}_{L_{n}}$ defined below), induced by an involutive Jordan $\ast$-isomorphism $\theta : \mathcal{J}_{L_{m}} \to \mathcal{J}_{L_{n}}$ that correlates two sectors $m \neq n$. In either case, every element of $\mathcal{F}(\Phi_{A})$ is block-diagonal with respect to the $N$ sectors and takes the form $X_{L_{n}} \otimes \sigma_{R_{n}}$ on each sector $n$.

The proof is rather long and technical, so the uninterested reader can take Eq.~\eqref{eqa:structureFixedPointInit} for granted and advance to the next section. The derivation of Eq.~\eqref{eqa:structureFixedPointInit} proceeds in three steps. First, we apply a similarity transformation to the map $\Phi_{A}$ to make it unital and study its fixed-point set. Second, we analyze the block-tensor structure of the reduced state $\rho_{A} = \operatorname{tr}_{B} (\rho^{\text{th}})$. And third, we return to the fixed-point set of the original map $\Phi_{A}$ for the final characterization.

\subsubsection{Similarity transformation}

Let us fix an arbitrary $t \geq t_{0}$ and write $\Phi_{A} \equiv \Phi_{A}(t, t_{0})$. The reduced thermal state $\rho_{A}$ is a positive-definite (full rank) fixed point of $\Phi_{A}$, $\Phi_{A}(\rho_{A}) = \rho_{A}$. We can thus define a similarity-transformed map
\begin{equation}
	\tilde{\Phi}_{A}(X) \coloneq \rho_{A}^{-1/2}\Phi_{A}(\rho_{A}^{1/2} X \rho_{A}^{1/2})\rho_{A}^{-1/2},
\end{equation}
with the property that $Y \in \mathcal{F}(\Phi_{A})$ if and only if $X = \rho_{A}^{-1/2} Y \rho_{A}^{-1/2} \in \mathcal{F}(\tilde{\Phi}_{A})$, yielding the bijection
\begin{equation}
	\mathcal{F}(\Phi_{A}) = \rho_{A}^{1/2}\mathcal{F}(\tilde{\Phi}_{A})\rho_{A}^{1/2}.
	\label{eqa:bijection}
\end{equation}
We can therefore turn our attention to the fixed-point set $\mathcal{F}(\tilde{\Phi}_{A})$ instead, which is easier to characterize than $\mathcal{F}(\Phi_{A})$ as $\tilde{\Phi}_{A}$ is a Hermiticity-preserving positive unital map (note that $\tilde{\Phi}_{A}(\mathbb{1}_{A}) = \mathbb{1}_{A}$) whose Hilbert-Schmidt adjoint preserves the faithful state $\rho_{A}$, $\operatorname{tr}(\rho_{A} X_{A}) = \operatorname{tr}[\rho_{A} \tilde{\Phi}_{A}(X_{A})]$. By Kadison's inequality for positive unital maps~\cite{Kadison1952}, $\tilde{\Phi}_{A}(X^{2}) \geq \tilde{\Phi}_{A}(X)^{2}$ for any Hermitian $X \in \mathcal{L}(\mathcal{H}_{A})$. Therefore, if $X$ is a Hermitian fixed point of $\tilde{\Phi}_{A}$, we have $\tilde{\Phi}_{A}(X^{2}) - X^{2} \geq 0$ and $\operatorname{tr}[\rho_{A}(\tilde{\Phi}_{A}(X^{2}) - X^{2})] = 0$ which, together with $\rho_{A} > 0$, imply $\tilde{\Phi}_{A}(X^{2}) = X^{2}$. That is, if $X$ is Hermitian and $X \in \mathcal{F}(\tilde{\Phi}_{A})$, then $X^{2} \in \mathcal{F}(\tilde{\Phi}_{A})$. Now, take $X, Y \in \mathcal{F}(\tilde{\Phi}_{A})$ and Hermitian. Then,
\begin{equation}
	X \circ Y \coloneq \frac{1}{2}(XY + YX) = \frac{1}{2}[(X + Y)^{2} - X^{2} - Y^{2}] \in \mathcal{F}(\tilde{\Phi}_{A}).
\end{equation}
Thus, the real subspace of Hermitian fixed points $\mathcal{F}(\tilde{\Phi}_{A})_{\text{sh}} \coloneq \mathcal{F}(\tilde{\Phi}_{A}) \cap \mathrm{Herm}(\mathcal{H}_{A})$ is a real unital Jordan operator algebra (a $JC$-algebra). Because $\tilde{\Phi}_{A}$ is Hermiticity-preserving, $\tilde{\Phi}_{A}(Z^{\dagger}) = \tilde{\Phi}_{A}(Z)^{\dagger}$, meaning $\mathcal{F}(\tilde{\Phi}_{A})$ is $\ast$-closed. Consequently, for any $Z \in \mathcal{F}(\tilde{\Phi}_{A})$, its Hermitian and skew-Hermitian parts $X = (Z + Z^{\dagger}) / 2$ and $Y = (Z - Z^{\dagger}) / 2i$ lie in $\mathcal{F}(\tilde{\Phi}_{A})_{\text{sh}}$. By the bilinearity of the Jordan product, $\mathcal{F}(\tilde{\Phi}_{A}) = \mathcal{F}(\tilde{\Phi}_{A})_{\text{sh}} + i\mathcal{F}(\tilde{\Phi}_{A})_{\text{sh}}$ is closed under the Jordan product $X \circ Y$ for all (not necessarily Hermitian) $X, Y \in \mathcal{F}(\tilde{\Phi}_{A})$ and is $\ast$-closed. That is, $\mathcal{F}(\tilde{\Phi}_{A})$ is a finite-dimensional unital complex Jordan $\ast$-algebra, i.e., the complexification of the $JC$-algebra $\mathcal{F}(\tilde{\Phi}_{A})_{\text{sh}}$.

By the structure theorem for finite-dimensional $JC$-algebras~\cite{Stormer1984_ap}, $\mathcal{F}(\tilde{\Phi}_{A})_{\text{sh}}$ is semisimple and decomposes into a direct sum of simple unital $JC$-algebras. Upon complexification, $\mathcal{F}(\tilde{\Phi}_{A}) = \bigoplus_{k=1}^{K} \mathcal{J}_{k}$ via mutually orthogonal central projections $\{\tilde{\Pi}_{k}\}_{k=1}^{K} \subseteq \mathcal{F}(\tilde{\Phi}_{A})$ satisfying $\sum_{k=1}^{K} \tilde{\Pi}_{k} = \mathbb{1}_{A}$. Furthermore, because $\mathcal{F}(\tilde{\Phi}_{A})$ is $\ast$-closed, its commutant $\mathcal{F}(\tilde{\Phi}_{A})^{\prime}$ is a finite-dimensional associative unital $C^{\ast}$-algebra. According to the Artin-Wedderburn theorem~\cite{Davidson1996}, the action of $\mathcal{F}(\tilde{\Phi}_{A})^{\prime}$ induces a decomposition of the underlying Hilbert space into orthogonal sectors,
\begin{equation}
	\mathcal{H}_{A} = \bigoplus_{n=1}^{N} \mathcal{H}_{L_{n}} \otimes \mathcal{H}_{R_{n}},
\end{equation}
such that, up to unitary equivalence,
\begin{equation}
	\mathcal{F}(\tilde{\Phi}_{A})^{\prime} = \bigoplus_{n=1}^{N} \mathbb{1}_{L_{n}} \otimes \mathcal{L}(\mathcal{H}_{R_{n}}),
\end{equation}
and the double commutant (which equals the associative $C^{\ast}$-algebra generated by $\mathcal{F}(\tilde{\Phi}_{A})$) is
\begin{equation}
	\mathcal{F}(\tilde{\Phi}_{A})^{\prime \prime} = \bigoplus_{n=1}^{N} \mathcal{L}(\mathcal{H}_{L_{n}}) \otimes \mathbb{1}_{R_{n}}.
\end{equation}

Let $\Pi_{n}$ denote the orthogonal projector onto the $n$-th sector $\mathcal{H}_{L_{n}} \otimes \mathcal{H}_{R_{n}}$. By the classification of finite-dimensional simple JC-algebras~\cite{Stormer1984_ap}---noting that the exceptional Albert algebra $H_{3}(\mathbb{O})$ cannot embed into $\mathcal{L}(\mathcal{H}_{A})$, while $\mathbb{R}$, the real symmetric algebras $H_{d} (\mathbb{R})$ ($d \geq 2$), the quaternionic Hermitian algebras $H_{d} (\mathbb{H})$ ($d \geq 3$), and the even-generator spin factors $V_{2r}$ ($r \geq 1$, whose universal $C^{\ast}$-algebra is the simple complex Clifford algebra $\mathbb{C}\ell_{2r} \cong M_{2^{r}}(\mathbb{C})$) all have simple universal enveloping $C^{\ast}$-algebras---the associative $C^{\ast}$-algebra generated by each simple summand $\mathcal{J}_{k}$ is either simple, consisting of a single sector $n$ with $\tilde{\Pi}_{k} = \Pi_{n} \in \mathcal{F}(\tilde{\Phi}_{A})$, or the direct sum of two sectors $m \neq n$ with $\tilde{\Pi}_{k} = \Pi_{m} + \Pi_{n} \in \mathcal{F}(\tilde{\Phi}_{A})$, where $\mathcal{H}_{L_{m}} \cong \mathcal{H}_{L_{n}} \cong \mathbb{C}^{d_{k}}$ ($d_{k} \geq 2$, identified via a fixed unitary $V : \mathcal{H}_{L_{m}} \to \mathcal{H}_{L_{n}}$) and $\mathcal{J}_{k} = \{(X \otimes \mathbb{1}_{R_{m}}) \oplus (\theta(X) \otimes \mathbb{1}_{R_{n}}) \, | \, X \in \mathcal{J}_{L_{m}}\}$. Here $\mathcal{J}_{L_{m}} \subseteq \mathcal{L}(\mathcal{H}_{L_{m}})$ is an irreducible unital complex Jordan $\ast$-algebra, and
$\theta : \mathcal{J}_{L_{m}} \to \mathcal{J}_{L_{n}}$ is an involutive Jordan
$\ast$-isomorphism ($\theta^{2} = \mathrm{id}$ under the identification $V$). Specifically, a two-sector simple summand $\mathcal{J}_{k}$ is either:
\begin{enumerate}
    \item[(i)] the full matrix Jordan algebra $\mathcal{J}_{L_{m}} = \mathcal{L}(\mathbb{C}^{d_{k}})$ ($d_{k} \geq 2$, which includes the $3$-generator spin factor $V_{3} \cong H_{2}(\mathbb{C})$), with $\theta(X) = X^{T}$ in a suitable fixed orthonormal basis of $\mathbb{C}^{d_{k}}$; or
    \item[(ii)] a two-sector representation of an odd-generator spin factor $V_{2r+1}$ ($r \geq 2$, $d_{k} = 2^{r}$, which includes $H_{2} (\mathbb{H}) \cong V_{5}$), whose universal $C^{\ast}$-algebra is $\mathbb{C}\ell_{2r+1} \cong M_{2^{r}}(\mathbb{C}) \oplus M_{2^{r}}(\mathbb{C})$. It is generated as a Jordan algebra by $\mathbb{1}_{L_{m}}$ and $2r+1$ mutually anticommuting Hermitian unitary operators $\{u_{1}, \dots, u_{2r+1}\} \subseteq \mathcal{L}(\mathbb{C}^{2^{r}})$, with $\theta(\mathbb{1}_{L_{m}}) = \mathbb{1}_{L_{n}}$ and $\theta(u_{j}) = -u_{j}$.
\end{enumerate}
In all cases, because $\mathcal{F}(\tilde{\Phi}_{A}) \subseteq \mathcal{F}(\tilde{\Phi}_{A})^{\prime \prime}$, the projection of $\mathcal{F}(\tilde{\Phi}_{A})$ onto each sector $n$ has the form $\mathcal{J}_{L_{n}} \otimes \mathbb{1}_{R_{n}}$, where
$\mathcal{J}_{L_{n}} \subseteq \mathcal{L}(\mathcal{H}_{L_{n}})$ is a simple unital
complex Jordan $\ast$-algebra with trivial commutant, $\mathcal{J}_{L_{n}}^{\prime} = \mathbb{C}\mathbb{1}_{L_{n}}$, so that
\begin{equation}
    \mathcal{F}(\tilde{\Phi}_{A}) \subseteq \bigoplus_{n=1}^{N} \mathcal{J}_{L_{n}} \otimes \mathbb{1}_{R_{n}}.
    \label{eqa:structureFixedPoint}
\end{equation}

\subsubsection{Block-tensor structure of the faithful state}
\label{subsec:G2}

Let us consider the Ces\`aro mean
\begin{equation}
	\tilde{P} \coloneq \lim_{M \to \infty} \frac{1}{M} \sum_{m=1}^{M} \big( \tilde{\Phi}_{A} \big)^{m},
	\label{eqa:cesaro}
\end{equation}
which is a positive unital projection onto $\mathcal{F}(\tilde{\Phi}_{A})$. That is, $\tilde{P} \geq 0$, $\tilde{P}(\mathbb{1}_{A}) = \mathbb{1}_{A}$, $\tilde{P}^{2} = \tilde{P}$, and $\mathrm{Im}(\tilde{P}) = \mathcal{F}(\tilde{\Phi}_{A})$. Additionally, $\operatorname{tr}[\rho_{A} \tilde{P}(Y)] = \operatorname{tr}(\rho_{A} Y)$ for all $Y \in \mathcal{L}(\mathcal{H}_{A})$. Note that $\tilde{P}$ is well-defined. Indeed, on the real subspace of Hermitian operators $\mathrm{Herm}(\mathcal{H}_{A})$, define the weighted norm $\|X\|_{\rho_{A}} \coloneq \sqrt{\operatorname{tr}(\rho_{A} X^{2})}$. Since $\tilde{\Phi}_{A}$ is positive, unital, and satisfies $\operatorname{tr}[\rho_{A} \tilde{\Phi}_{A}(\cdot)] = \operatorname{tr}(\rho_{A} \cdot)$, Kadison's inequality yields $\|\tilde{\Phi}_{A}(X)\|_{\rho_{A}}^{2} = \operatorname{tr}[\rho_{A} \tilde{\Phi}_{A}(X)^{2}] \leq \operatorname{tr}[\rho_{A} \tilde{\Phi}_{A}(X^{2})] = \operatorname{tr}(\rho_{A} X^{2}) = \|X\|_{\rho_{A}}^{2}$ for all $X \in \mathrm{Herm}(\mathcal{H}_{A})$, so $\tilde{\Phi}_{A}$ is a contraction on $\mathrm{Herm}(\mathcal{H}_{A})$. Decomposing any $Z \in \mathcal{L}(\mathcal{H}_{A})$ into Hermitian parts $Z = X + iY$, Hermiticity-preservation of $\tilde{\Phi}_{A}$ ensures that all powers $(\tilde{\Phi}_{A})^{m}$ are uniformly bounded on the finite-dimensional space $\mathcal{L}(\mathcal{H}_{A})$ (so all eigenvalues of $\tilde{\Phi}_{A}$ on the unit circle are semisimple), which by the finite-dimensional mean ergodic theorem~\cite{Krengel1985} guarantees that the Ces\`aro mean in Eq.~\eqref{eqa:cesaro} converges.

By a theorem of Effros and St{\o}rmer~\cite{Effros1979}, $\tilde{P}(X \circ Y) = \tilde{P}(X \circ \tilde{P}(Y))$ for all $X \in \mathcal{F}(\tilde{\Phi}_{A})$ and all $Y \in \mathcal{L}(\mathcal{H}_{A})$. Since $\mathcal{F}(\tilde{\Phi}_{A})$ is closed under the Jordan product, the element $X \circ \tilde{P}(Y)$ already lies in $\mathcal{F}(\tilde{\Phi}_{A})$ and is fixed by $\tilde{P}$. Therefore, we obtain the property
\begin{equation}
	\tilde{P}(X \circ Y) = X \circ \tilde{P}(Y) \quad \forall X \in \mathcal{F}(\tilde{\Phi}_{A}) \text{ and } \forall Y \in \mathcal{L}(\mathcal{H}_{A}).
	\label{eq:G_S12}
\end{equation}
Using the Jordan identity $XYX = 2X \circ (X \circ Y) - X^{2} \circ Y$ together with the fact that $X^{2} \in \mathcal{F}(\tilde{\Phi}_{A})$ whenever $X \in \mathcal{F}(\tilde{\Phi}_{A})$, Eq.~\eqref{eq:G_S12} implies
\begin{equation}
	\tilde{P}(XYX) = X \tilde{P}(Y) X \quad \forall X \in \mathcal{F}(\tilde{\Phi}_{A}) \text{ and } \forall Y \in \mathcal{L}(\mathcal{H}_{A}).
	\label{eq:G_S13}
\end{equation}
With Eqs.~\eqref{eq:G_S12} and \eqref{eq:G_S13} we can now proceed to determine the structure of $\rho_{A}$.

First, we show that $\tilde{P}(\Pi_{n} Y \Pi_{n^{\prime}}) = 0$ for all $n \neq n^{\prime}$ and all $Y \in \mathcal{L}(\mathcal{H}_{A})$. Let $\Pi_{n}$ belong to the simple Jordan summand $\mathcal{J}_{k}$ and $\Pi_{n^{\prime}}$ belong to $\mathcal{J}_{k^{\prime}}$. If $k \neq k^{\prime}$, let $W \coloneq \Pi_{n} Y \Pi_{{n}^{\prime}}$. Since $\Pi_{n} \leq \tilde{\Pi}_{k}$, $\Pi_{n^{\prime}} \leq \tilde{\Pi}_{k^{\prime}}$, and $\tilde{\Pi}_{k} \tilde{\Pi}_{k^{\prime}} = 0$, we have $\tilde{\Pi}_{k} W = W$ and $W \tilde{\Pi}_{k} = 0$, so $\tilde{\Pi}_{k} \circ W = \frac{1}{2}W$. Applying $\tilde{P}$ via Eq.~\eqref{eq:G_S12} yields $\frac{1}{2}\tilde{P}(W) = \tilde{P}(\tilde{\Pi}_{k} \circ W) = \tilde{\Pi}_{k} \circ \tilde{P}(W) = \tilde{\Pi}_{k} \tilde{P}(W)$, where the last equality holds because $\tilde{\Pi}_{k}$ is a central projection of $\mathcal{F}(\tilde{\Phi}_{A})$ and therefore commutes with $\tilde{P}(W) \in \mathcal{F}(\tilde{\Phi}_{A})$. Left-multiplying $\tilde{P}(W) = 2\tilde{\Pi}_{k}\tilde{P}(W)$ by $\tilde{\Pi}_{k}$ gives $\tilde{\Pi}_{k} \tilde{P}(W) = 2\tilde{\Pi}_{k}\tilde{P}(W)$, whence $\tilde{\Pi}_k\tilde{P}(W) = 0$ and thus $\tilde{P}(W) = 0$.

If $k = k^{\prime}$ with $n \neq n^{\prime}$, we consider the two cases (i) and (ii) for the two-sector summand $\mathcal{J}_{k}$:

\begin{itemize}
\item \textit{Case (i):} $\mathcal{J}_{k} = \{(X \otimes \mathbb{1}_{R_{n}}) \oplus (X^{T} \otimes \mathbb{1}_{R_{n^{\prime}}}) \, | \, X \in \mathcal{L}(\mathbb{C}^{d_{k}})\}$ ($d_{k} \geq 2$). For $W = \Pi_{n} Y \Pi_{n^{\prime}}$, since $\tilde{\Pi}_{k} W \tilde{\Pi}_{k} = W$, Eq.~\eqref{eq:G_S13} gives $\tilde{P}(W) = \tilde{\Pi}_{k} \tilde{P}(W) \tilde{\Pi}_{k} \in \mathcal{J}_{k}$, so $\tilde{P}(W) = (X_{0} \otimes \mathbb{1}_{R_{n}}) \oplus (X_{0}^{T} \otimes \mathbb{1}_{R_{n^{\prime}}})$
for some $X_{0} \in \mathcal{L}(\mathbb{C}^{d_{k}})$. Let $\{\lvert i \rangle\}_{i=1}^{d_{k}}$ be the fixed orthonormal basis of $\mathbb{C}^{d_{k}}$ in which the transposition $X \mapsto X^{T}$ is defined. For any pair of distinct indices $1 \leq i < j \leq d_{k}$, set $p_{ij} \coloneq \lvert i \rangle\langle i \rvert + \lvert j \rangle\langle j \rvert$, $\sigma_{x}^{(ij)} \coloneq \lvert i \rangle\langle j \rvert + \lvert j \rangle\langle i \rvert$, $\sigma_{y}^{(ij)} \coloneq \mathrm{i}(\lvert i \rangle\langle j \rvert - \lvert j \rangle\langle i \rvert)$, and $\sigma_{z}^{(ij)} \coloneq \lvert i \rangle\langle i \rvert - \lvert j \rangle\langle j \rvert$, and define the four Hermitian elements of $\mathcal{J}_{k}$:
\begin{equation}
    \begin{aligned}
        P_{ij} & \coloneq (p_{ij} \otimes \mathbb{1}_{R_{n}}) \oplus (p_{ij} \otimes \mathbb{1}_{R_{n^{\prime}}}) \\
        S_{ij} & \coloneq (\sigma_{x}^{(ij)} \otimes \mathbb{1}_{R_{n}}) \oplus (\sigma_{x}^{(ij)} \otimes \mathbb{1}_{R_{n^{\prime}}}) \\
        A_{ij} & \coloneq (\sigma_{y}^{(ij)} \otimes \mathbb{1}_{R_{n}}) \oplus (-\sigma_{y}^{(ij)} \otimes \mathbb{1}_{R_{n^{\prime}}}) \\
        D_{ij} & \coloneq (\sigma_{z}^{(ij)} \otimes \mathbb{1}_{R_{n}}) \oplus (\sigma_{z}^{(ij)} \otimes \mathbb{1}_{R_{n^{\prime}}})     
    \end{aligned}
\end{equation}
Let $Z \coloneq P_{ij} W P_{ij}$ and define $U_{ij} \coloneq S_{ij} D_{ij} A_{ij}$. Because $\sigma_{x}^{(ij)}\sigma_{z}^{(ij)}\sigma_{y}^{(ij)} = -\mathrm{i} p_{ij}$ and the transpose reverses the sign of the $n^{\prime}$-block of $A_{ij}$, we obtain
\begin{equation}
    U_{ij} = -\mathrm{i} P_{ij}(\Pi_{n} - \Pi_{n^{\prime}}), \qquad
    U_{ij}^{\dagger} = A_{ij} D_{ij} S_{ij} = \mathrm{i} P_{ij}(\Pi_{n} - \Pi_{n^{\prime}}).
\end{equation}
Since $Z = P_{ij}(\Pi_{n} W \Pi_{n^{\prime}})P_{ij}$ is off-diagonal between sectors $n$ and $n^{\prime}$, we have $U_{ij} Z U_{ij}^{\dagger} = P_{ij}(\Pi_{n} - \Pi_{n^{\prime}}) Z (\Pi_{n} - \Pi_{n^{\prime}}) P_{ij} = -Z$. Conversely, since $\tilde{P}(Z) = P_{ij}\tilde{P}(W)P_{ij} \in \mathcal{J}_{k}$ is block-diagonal, $U_{ij}\tilde{P}(Z)U_{ij}^{\dagger} = +\tilde{P}(Z)$. Applying Eq.~\eqref{eq:G_S13} three times sequentially with $A_{ij}$, $D_{ij}$, and $S_{ij}$ yields
\begin{equation}
    -\tilde{P}(Z) = \tilde{P}(-Z) = \tilde{P}(U_{ij} Z U_{ij}^{\dagger})
    = U_{ij}\tilde{P}(Z)U_{ij}^{\dagger} = +\tilde{P}(Z),
\end{equation}
so $P_{ij}\tilde{P}(W)P_{ij} = \tilde{P}(Z) = 0$. In particular, $\langle i \rvert X_{0} \lvert i \rangle = \langle j \rvert X_{0} \vert j\rangle = \langle i \rvert X_{0} \lvert j\rangle = \langle j \rvert X_{0} \lvert i \rangle = 0$. Since this holds for every pair $1 \leq i < j \leq d_{k}$ (and $d_{k} \geq 2$), it follows that $X_{0} = 0$ and thus $\tilde{P}(W) = 0$.

\item \textit{Case (ii):} $\mathcal{J}_{k}$ is a two-sector odd-generator spin factor generated by $\tilde{\Pi}_{k}$ and $U_{j} \coloneq (u_{j} \otimes \mathbb{1}_{R_{n}}) \oplus (-u_{j} \otimes \mathbb{1}_{R_{n^{\prime}}}) \in \mathcal{J}_{k}$ ($j = 1, \dots, 2r+1$, $r \geq 2$, $d_{k} = 2^r$), where $u_{j}^{\dagger} = u_{j}$, $u_{j}^{2} = \mathbb{1}_{L_{n}}$, and $u_{i} \circ u_{j} = \delta_{ij}\mathbb{1}_{L_{n}}$. Set $\Omega \coloneq u_{1} u_{2} \cdots u_{2r+1} \in \mathcal{L}(\mathcal{H}_{L_{n}})$ and $U_\Omega \coloneq U_{1} U_{2} \cdots U_{2r+1}$. Because each $u_{j}$ anticommutes with the $2r$
other generators and commutes with itself, $u_{j} \Omega = (-1)^{2r}\Omega u_{j} = \Omega u_{j}$ for all $j$, so $\Omega \in \mathcal{J}_{L_{n}}^{\prime} = \mathbb{C}\mathbb{1}_{L_{n}}$. Since $\Omega$ is unitary, $\Omega = \omega \mathbb{1}_{L_{n}}$ for some $\omega \in \mathbb{C}$ with $\lvert \omega \rvert = 1$. On sector $n^{\prime}$ each factor carries a minus sign, yielding $(-1)^{2r+1} = -1$, and hence
\begin{equation}
    U_{\Omega} = \omega(\Pi_{n} - \Pi_{n^{\prime}}), \qquad
    U_{\Omega}^{\dagger} = U_{2r+1} \cdots U_{2} U_{1} = \bar{\omega}(\Pi_{n} - \Pi_{n^{\prime}}).
\end{equation}
For any off-diagonal $W = \Pi_{n} Y \Pi_{n^{\prime}}$, we therefore have $U_{\Omega} W U_{\Omega}^{\dagger} = \lvert \omega \rvert^{2} (\Pi_{n} - \Pi_{n^{\prime}}) W (\Pi_{n} - \Pi_{n^{\prime}}) = -W$, whereas $\tilde{P}(W) = \tilde{\Pi}_{k} \tilde{P}(W) \tilde{\Pi}_{k} \in \mathcal{J}_{k}$ is block-diagonal and satisfies $U_{\Omega} \tilde{P}(W) U_{\Omega}^{\dagger} = +\tilde{P}(W)$. Applying Eq.~\eqref{eq:G_S13} $2r+1$ times sequentially with $U_{2r+1}, \dots, U_{1}$ gives
\begin{equation}
    -\tilde{P}(W) = \tilde{P}(-W) = \tilde{P}(U_{\Omega} W U_{\Omega}^{\dagger})
    = U_{\Omega} \tilde{P}(W) U_{\Omega}^{\dagger} = +\tilde{P}(W),
\end{equation}
forcing $\tilde{P}(W) = 0$.
\end{itemize}

Consequently, $\tilde{P}(\Pi_{n} Y \Pi_{n^{\prime}}) = 0$ for all $n \neq n^{\prime}$, which implies $\tilde{P}(Y) = \tilde{P}\left(\sum_{n=1}^{N} \Pi_{n} Y \Pi_{n}\right)$. Therefore,
\begin{equation}
	\begin{aligned}
	\operatorname{tr} (\rho_{A} Y) & = \operatorname{tr}[\rho_{A} \tilde{P}(Y)] = \operatorname{tr} \left[\rho_{A} \tilde{P}\left(\sum_{n=1}^{N} \Pi_{n} Y \Pi_{n}\right)\right] = \operatorname{tr} \left[\rho_{A} \sum_{n=1}^N \Pi_{n} Y \Pi_{n}\right] \\
& = \operatorname{tr} \left[\left(\sum_{n=1}^N \Pi_{n} \rho_{A} \Pi_{n}\right) Y\right] \quad \forall Y \in \mathcal{L}(\mathcal{H}_{A}).
	\end{aligned}
\end{equation}
This implies
\begin{equation}
	\rho_{A} = \bigoplus_{n=1}^N \rho_{A_{n}} \quad \text{with} \quad \rho_{A_{n}} = \Pi_{n} \rho_{A} \Pi_{n} > 0.
\label{eq:G_S19}
\end{equation}
Here we are slightly abusing notation and by $\rho_{A_{n}}$ we mean the restriction of $\Pi_{n} \rho_{A} \Pi_{n}$ to $\mathcal{H}_{L_{n}} \otimes \mathcal{H}_{R_{n}}$.

Now we will show how each $\rho_{A_{n}}$ factorizes into a simple tensor product. Fix a sector $n$ belonging to the simple summand $\mathcal{J}_{k}$. For any $Y_{R_{n}} \in \mathcal{L}(\mathcal{H}_{R_{n}})$, let $C(Y_{R_{n}}) \in \mathcal{L}(\mathcal{H}_{L_{n}})$ be the unique operator satisfying
\begin{equation}
	\frac{1}{\dim(\mathcal{H}_{R_{n}})} \operatorname{tr}\big[\Pi_{n} \tilde{P}(X_{L_{n}} \otimes Y_{R_{n}}) \Pi_{n}\big] = \operatorname{tr}_{L_{n}}\big[C(Y_{R_{n}}) X_{L_{n}}\big] \quad \forall X_{L_{n}} \in \mathcal{L}(\mathcal{H}_{L_{n}}),
	\label{eq:G_S20}
\end{equation}
where $Z_{n} \coloneq X_{L_{n}} \otimes Y_{R_{n}}$ has zero support outside sector $n$. Because $\mathcal{J}_{k}$ is a (complex) vector space, for any $B_{L_{n}} \in \mathcal{J}_{L_{n}}$ there exists a unique block-diagonal element $B \in \mathcal{J}_{k} \subseteq \mathcal{F}(\tilde{\Phi}_{A})$ whose $n$-th block is $\Pi_{n} B \Pi_{n} = B_{n} \coloneq B_{L_{n}} \otimes \mathbb{1}_{R_{n}}$. Since $B$ is block-diagonal, $B Z_{n} B = B_{n} Z_{n} B_{n}$, $B \circ Z_{n} = B_{n} \circ Z_{n}$, and $B^{2} \circ Z_{n} = B_{n}^{2} \circ Z_{n}$. First, taking $B_{L_{n}} = B_{L_{n}}^{\dagger} \in \mathcal{J}_{L_{n}}$ to be Hermitian, cyclicity of the trace and Eqs.~\eqref{eq:G_S12} and \eqref{eq:G_S13} yield
\begin{equation}
	\begin{aligned}
		\operatorname{tr}_{L_{n}}\big[C(Y_{R_{n}}) B_{L_{n}} X_{L_{n}} B_{L_{n}}\big] & = \frac{1}{\dim(\mathcal{H}_{R_{n}})} \operatorname{tr}\big[\Pi_{n} \tilde{P}(B Z_{n} B) \Pi_{n}\big] = \frac{1}{\dim(\mathcal{H}_{R_{n}})} \operatorname{tr}\big[B_{n} \Pi_{n} \tilde{P}(Z_{n}) \Pi_{n} B_{n}\big] \\
		& = \frac{1}{\dim(\mathcal{H}_{R_{n}})} \operatorname{tr}\big[B_{n}^{2} \circ \Pi_{n} \tilde{P}(Z_{n}) \Pi_{n}\big] = \frac{1}{\dim(\mathcal{H}_{R_{n}})} \operatorname{tr}\big[\Pi_{n} \tilde{P}(B^{2} \circ Z_{n}) \Pi_{n}\big] \\
		& = \operatorname{tr}_{L_{n}}\big[C(Y_{R_{n}})(B_{L_{n}}^{2} \circ X_{L_{n}})\big].
	\end{aligned}
	\label{eq:G_S21}
\end{equation}
Using $\operatorname{tr}_{L_{n}}[C(Y_{R_{n}})(B_{L_{n}}^{2} \circ X_{L_{n}})] = \operatorname{tr}_{L_{n}}[(B_{L_{n}}^{2} \circ C(Y_{R_{n}})) X_{L_{n}}]$, Eq.~\eqref{eq:G_S21} holds for all $X_{L_{n}}$, so we obtain $B_{L_{n}} C(Y_{R_{n}}) B_{L_{n}} = B_{L_{n}}^{2} \circ C(Y_{R_{n}})$, which is equivalent to $[B_{L_{n}}, [B_{L_{n}}, C(Y_{R_{n}})]] = 0$. Because $B_{L_{n}}$ is Hermitian, $\operatorname{tr}_{L_{n}}([B_{L_{n}}, C(Y_{R_{n}})]^{\dagger} [B_{L_{n}}, C(Y_{R_{n}})]) = \operatorname{tr}_{L_{n}}(C(Y_{R_{n}})^{\dagger} [B_{L_{n}}, [B_{L_{n}}, C(Y_{R_{n}})]]) = 0$ (noting that $[B_{L_{n}}, C]^{\dagger} = [C^{\dagger}, B_{L_{n}}]$), which reduces to $[B_{L_{n}}, C(Y_{R_{n}})] = 0$ for all Hermitian $B_{L_{n}} \in \mathcal{J}_{L_{n}}$ (and by linearity, for all $B_{L_{n}} \in \mathcal{J}_{L_{n}}$). Therefore,
\begin{equation}
	C(Y_{R_{n}}) \in \mathcal{J}_{L_{n}}^{\prime} = \mathbb{C}\mathbb{1}_{L_{n}}.
	\label{eq:G_S22}
\end{equation}
We may thus write $C(Y_{R_{n}}) = c_{n}(Y_{R_{n}})\mathbb{1}_{L_{n}}$ for a linear functional $c_{n} : \mathcal{L}(\mathcal{H}_{R_{n}}) \to \mathbb{C}$. For any $Y_{R_{n}} \geq 0$, positivity of $\tilde{P}$ implies $\Pi_{n} \tilde{P}(\mathbb{1}_{L_{n}} \otimes Y_{R_{n}})\Pi_{n} \geq 0$, so $c_{n}(Y_{R_{n}})\dim(\mathcal{H}_{L_{n}}) = \dim(\mathcal{H}_{R_{n}})^{-1}\operatorname{tr}[\Pi_{n} \tilde{P}(\mathbb{1}_{L_{n}} \otimes Y_{R_{n}})\Pi_{n}] \ge 0$, showing that $c_{n}$ is a positive linear functional. Moreover,
$\alpha_{n} \coloneq c_{n}(\mathbb{1}_{R_{n}}) > 0$. Indeed, evaluating Eq.~\eqref{eq:G_S20} at $X_{L_{n}} = \mathbb{1}_{L_{n}}$ and $Y_{R_{n}} = \mathbb{1}_{R_{n}}$ gives $\operatorname{tr}[\Pi_{n} \tilde{P}(\Pi_{n})\Pi_{n}] = \alpha_{n} \text{dim}(\mathcal{H}_{L_{n}})\text{dim}(\mathcal{H}_{R_{n}})$. If $\alpha_{n} = 0$, then since $\tilde{P}(\Pi_{n}) \geq 0$ we obtain $\Pi_{n} \tilde{P}(\Pi_{n})\Pi_{n} = 0$. Because $\tilde{\Pi}_{k} \Pi_{n} \tilde{\Pi}_{k} = \Pi_{n}$, Eq.~\eqref{eq:G_S13} gives $\tilde{P}(\Pi_{n}) \in \mathcal{J}_{k}$; hence in both the single-sector case and the two-sector case (via the bijection $\theta$ locking the two blocks of $\mathcal{J}_{k}$), vanishing of the $n$-th block forces $\tilde{P}(\Pi_{n}) = 0$ globally. This implies $\operatorname{tr}(\rho_{A_{n}}) = \operatorname{tr}(\rho_A \Pi_{n}) = \operatorname{tr}[\rho_A \tilde{P}(\Pi_{n})] = 0$, contradicting $\rho_{A_{n}} > 0$. (When $\Pi_{n} \in \mathcal{F}(\tilde{\Phi}_{A})$, we immediately have $\alpha_{n} = 1$; in the two-sector case, $\tilde{P}(\Pi_{m} + \Pi_{n}) = \Pi_{m} + \Pi_{n}$ together with $\theta(\mathbb{1}_{L_{m}}) = \mathbb{1}_{L_{n}}$ yields $\alpha_{m} + \alpha_{n} = 1$ with $\alpha_{m}, \alpha_{n} > 0$.) Thus, there exists a unique density matrix $\sigma_{R_{n}}$ on $\mathcal{H}_{R_{n}}$ such that $C(Y_{R_{n}}) = \alpha_{n} \operatorname{tr}_{R_{n}}(\sigma_{R_{n}} Y_{R_{n}})\mathbb{1}_{L_{n}}$. That is,
\begin{equation}
	\frac{1}{\dim(\mathcal{H}_{R_{n}})} \operatorname{tr}\big[\Pi_{n} \tilde{P}(X_{L_{n}} \otimes Y_{R_{n}}) \Pi_{n}\big] = \alpha_{n} \operatorname{tr}_{L_{n}}(X_{L_{n}}) \operatorname{tr}_{R_{n}}(\sigma_{R_{n}} Y_{R_{n}}).
	\label{eqa:sigma}
\end{equation}
Now, for any (not necessarily Hermitian) $B_{L_{n}} \in \mathcal{J}_{L_{n}}$ and its corresponding block-diagonal element $B \in \mathcal{J}_{k} \subseteq \mathcal{F}(\tilde{\Phi}_{A})$, cyclicity of the trace together with Eqs.~\eqref{eq:G_S12} and \eqref{eqa:sigma} yields
\begin{equation}
	\begin{aligned}
		\frac{1}{\dim(\mathcal{H}_{R_{n}})} \operatorname{tr}\big[(B_{L_{n}} \otimes \mathbb{1}_{R_{n}}) \Pi_{n} \tilde{P}(X_{L_{n}} \otimes Y_{R_{n}}) \Pi_{n}\big] &= \frac{1}{\dim(\mathcal{H}_{R_{n}})} \operatorname{tr}\big[\Pi_{n} \tilde{P}((B_{L_{n}} \circ X_{L_{n}}) \otimes Y_{R_{n}}) \Pi_{n}\big] \\
	& = \alpha_{n} \operatorname{tr}_{L_{n}}(B_{L_{n}} X_{L_{n}}) \operatorname{tr}_{R_{n}}(\sigma_{R_{n}} Y_{R_{n}}).
	\end{aligned}
	\label{eq:G_S24}
\end{equation}

Since $\rho_{A_{n}} > 0$, its partial trace $\operatorname{tr}_{R_{n}}(\rho_{A_{n}})$ is also a positive-definite operator. Let $p_{n} \coloneq \operatorname{tr}(\rho_{A_{n}}) > 0$ and define the positive-definite density matrix $\tau_{L_{n}} \coloneq \operatorname{tr}_{R_{n}}(\rho_{A_{n}})/p_{n}$. For any operator $M_{L_{n}} \in \mathcal{L}(\mathcal{H}_{L_{n}})$, we have $\operatorname{tr}(\rho_{A_{n}} M_{L_{n}} \otimes \mathbb{1}_{R_{n}}) = p_{n} \operatorname{tr}_{L_{n}}(\tau_{L_{n}} M_{L_{n}})$ and $\operatorname{tr}[(\tau_{L_{n}} \otimes \mathbb{1}_{R_{n}})(M_{L_{n}} \otimes \mathbb{1}_{R_{n}})] = \dim(\mathcal{H}_{R_{n}}) \operatorname{tr}_{L_{n}}(\tau_{L_{n}} M_{L_{n}})$. Therefore,
\begin{equation}
	\operatorname{tr}(\rho_{A_{n}} M_{L_{n}} \otimes \mathbb{1}_{R_{n}}) = \frac{p_{n}}{\dim(\mathcal{H}_{R_{n}})} \operatorname{tr}\big[(\tau_{L_{n}} \otimes \mathbb{1}_{R_{n}})(M_{L_{n}} \otimes \mathbb{1}_{R_{n}})\big].
	\label{eq:G_S25}
\end{equation}
For any operator $Z_{n} \in \mathcal{L}(\mathcal{H}_{L_{n}} \otimes \mathcal{H}_{R_{n}})$, $\Pi_{n} \tilde{P}(Z_{n}) \Pi_{n} \in \mathcal{J}_{L_{n}} \otimes \mathbb{1}_{R_{n}}$ and, therefore, it always has the form $M_{L_{n}} \otimes \mathbb{1}_{R_{n}}$ for some $M_{L_{n}} \in \mathcal{J}_{L_{n}}$. Define the normalized linear map $\tilde{Q}_{n}: \mathcal{L}(\mathcal{H}_{L_{n}}) \to \mathcal{J}_{L_{n}}$ by $\Pi_{n} \tilde{P}(X_{L_{n}} \otimes \mathbb{1}_{R_{n}}) \Pi_{n} = \alpha_{n} \tilde{Q}_{n}(X_{L_{n}}) \otimes \mathbb{1}_{R_{n}}$. Substituting $Y_{R_{n}} = \mathbb{1}_{R_{n}}$ into Eq.~\eqref{eq:G_S24} gives
\begin{equation}
	\operatorname{tr}_{L_{n}}\big[B_{L_{n}} \tilde{Q}_{n}(X_{L_{n}})\big] = \operatorname{tr}_{L_{n}}(B_{L_{n}} X_{L_{n}}) \quad \forall B_{L_{n}} \in \mathcal{J}_{L_{n}} \text{ and } \forall X_{L_{n}} \in \mathcal{L}(\mathcal{H}_{L_{n}})
	\label{eq:G_S26}
\end{equation}
In particular, $\tilde{Q}_{n}(B_{L_{n}}) = B_{L_{n}}$ for all $B_{L_{n}} \in \mathcal{J}_{L_{n}}$ ($\tilde{Q}_{n}^{2} = \tilde{Q}_{n}$) and, for any $V_{L_{n}}, W_{L_{n}} \in \mathcal{L}(\mathcal{H}_{L_{n}})$, since $\tilde{Q}_{n}(V_{L_{n}}) \in \mathcal{J}_{L_{n}}$, Eq.~\eqref{eq:G_S26} yields
\begin{equation}
	\operatorname{tr}_{L_{n}}\big[\tilde{Q}_{n}(V_{L_{n}}) W_{L_{n}}\big] = \operatorname{tr}_{L_{n}}\big[V_{L_{n}} \tilde{Q}_{n}(W_{L_{n}})\big]
	\label{eq:G_S27}
\end{equation}
and, since $\tilde{Q}_{n}$ is Hermiticity-preserving, $\operatorname{tr}_{L_{n}}[\tilde{Q}_{n}(V_{L_{n}})^{\dagger} W_{L_{n}}] = \operatorname{tr}_{L_{n}}[V_{L_{n}}^{\dagger} \tilde{Q}_{n}(W_{L_{n}})]$. Thus $\tilde{Q}_{n}$ is the orthogonal Hilbert-Schmidt projection onto $\mathcal{J}_{L_{n}}$. Moreover, by Eq.~\eqref{eq:G_S24}, for any $X_{L_{n}}$ and $Y_{R_{n}}$, the operator $\Pi_{n} \tilde{P}(X_{L_{n}} \otimes Y_{R_{n}}) \Pi_{n} = M_{L_{n}} \otimes \mathbb{1}_{R_{n}} \in \mathcal{J}_{L_{n}} \otimes \mathbb{1}_{R_{n}}$ satisfies
\begin{equation}
	\operatorname{tr}_{L_{n}}[B_{L_{n}} M_{L_{n}}] = \alpha_{n} \operatorname{tr}_{L_{n}}(B_{L_{n}} X_{L_{n}}) \operatorname{tr}_{R_{n}}(\sigma_{R_{n}} Y_{R_{n}}) = \alpha_{n} \operatorname{tr}_{L_{n}}\big[B_{L_{n}} \tilde{Q}_{n}(X_{L_{n}})\big] \operatorname{tr}_{R_{n}}(\sigma_{R_{n}} Y_{R_{n}})
\end{equation}
for all $B_{L_{n}} \in \mathcal{J}_{L_{n}}$, which uniquely determines
\begin{equation}
	\Pi_{n} \tilde{P}(X_{L_{n}} \otimes Y_{R_{n}}) \Pi_{n} = \alpha_{n} \operatorname{tr}_{R_{n}}(\sigma_{R_{n}} Y_{R_{n}}) \tilde{Q}_{n}(X_{L_{n}}) \otimes \mathbb{1}_{R_{n}}.
	\label{eq:G_S29}
\end{equation}

When $\Pi_{n} \in \mathcal{F}(\tilde{\Phi}_{A})$ ($\alpha_{n} = 1$), we have $\operatorname{tr}(\rho_{A_{n}} Z_{n}) = \operatorname{tr}[\rho_{A_{n}} \Pi_{n} \tilde{P}(Z_{n}) \Pi_{n}]$. Setting $Z_{n} = X_{L_{n}} \otimes \mathbb{1}_{R_{n}}$ and using Eqs.~\eqref{eq:G_S25}, \eqref{eq:G_S27}, and \eqref{eq:G_S29} gives
\begin{equation}
	\operatorname{tr}_{L_{n}}(\tau_{L_{n}} X_{L_{n}}) = \operatorname{tr}_{L_{n}}\big[\tau_{L_{n}} \tilde{Q}_{n}(X_{L_{n}})\big] = \operatorname{tr}_{L_{n}}\big[\tilde{Q}_{n}(\tau_{L_{n}}) X_{L_{n}}\big] \quad \forall X_{L_{n}} \in \mathcal{L}(\mathcal{H}_{L_{n}}),
	\label{eq:G_S30}
\end{equation}
which implies $\tau_{L_{n}} = \tilde{Q}_{n}(\tau_{L_{n}}) \in \mathcal{J}_{L_{n}}$. In the two-sector case where $\tilde{\Pi}_{k} = \Pi_{m} + \Pi_{n}$, recall that for any $W$ supported on $\tilde{\Pi}_{k}$, $\tilde{P}(W) \in \mathcal{J}_{k}$, so its $m$-th and $n$-th blocks are locked via $\Pi_{m} \tilde{P}(W) \Pi_{m} = M_{L_{m}} \otimes \mathbb{1}_{R_{m}} \iff \Pi_{n} \tilde{P}(W) \Pi_{n} = \theta(M_{L_{m}}) \otimes \mathbb{1}_{R_{n}}$ (with $\theta^{2} = \mathrm{id}$). By Eq.~\eqref{eq:G_S29} on sector $m$, the operator $W_{m} \coloneq \theta(\tilde{Q}_{n}(X_{L_{n}})) \otimes \mathbb{1}_{R_{m}}$ (noting that $\theta(\tilde{Q}_{n}(X_{L_{n}})) \in \mathcal{J}_{L_{m}}$ is fixed by $\tilde{Q}_{m}$ and $\operatorname{tr}_{R_{m}}(\sigma_{R_{m}} \mathbb{1}_{R_{m}}) = 1$) satisfies $\Pi_{m} \tilde{P}(W_{m}) \Pi_{m} = \alpha_{m} \theta(\tilde{Q}_{n}(X_{L_{n}})) \otimes \mathbb{1}_{R_{m}}$, which forces its $n$-th block to be $\Pi_{n} \tilde{P}(W_{m}) \Pi_{n} = \alpha_{m} \tilde{Q}_{n}(X_{L_{n}}) \otimes \mathbb{1}_{R_{n}}$. Consequently, the combined operator
\[
Z \coloneq (X_{L_{n}} \otimes Y_{R_{n}}) \oplus \left(-\frac{\alpha_{n}}{\alpha_{m}} \operatorname{tr}_{R_{n}}(\sigma_{R_{n}} Y_{R_{n}})\big[\theta(\tilde{Q}_{n}(X_{L_{n}})) \otimes \mathbb{1}_{R_{m}}\big]\right)
\]
satisfies $\Pi_{n} \tilde{P}(Z) \Pi_{n} = 0$ by Eq.~\eqref{eq:G_S29}, and hence $\tilde{P}(Z) = 0$ by the two-sector locking in $\mathcal{J}_{k}$. Evaluating $\operatorname{tr}(\rho_{A} Z) = \operatorname{tr}[\rho_{A} \tilde{P}(Z)] = 0$ then yields
\[
\operatorname{tr}\big[\rho_{A_{n}}(X_{L_{n}} \otimes Y_{R_{n}})\big] = \frac{\alpha_{n}}{\alpha_{m}} \operatorname{tr}_{R_{n}}(\sigma_{R_{n}} Y_{R_{n}})\, p_{m} \operatorname{tr}_{L_{m}}\big[\tau_{L_{m}} \theta(\tilde{Q}_{n}(X_{L_{n}}))\big].
\]
Setting $Y_{R_{n}} = \mathbb{1}_{R_{n}}$ gives $p_{n} \operatorname{tr}_{L_{n}}(\tau_{L_{n}} X_{L_{n}}) = (\alpha_{n} / \alpha_{m}) p_{m} \operatorname{tr}_{L_{m}}[\tau_{L_{m}} \theta(\tilde{Q}_{n}(X_{L_{n}}))]$. Replacing $X_{L_{n}}$ by $\tilde{Q}_{n}(X_{L_{n}})$ and using $\tilde{Q}_{n}^{2} = \tilde{Q}_{n}$ leaves the right-hand side unchanged, showing that $\operatorname{tr}_{L_{n}}(\tau_{L_{n}} X_{L_{n}}) = \operatorname{tr}_{L_{n}}[\tau_{L_{n}} \tilde{Q}_{n}(X_{L_{n}})]$, which again yields Eq.~\eqref{eq:G_S30} and $\tau_{L_{n}} \in \mathcal{J}_{L_{n}}$. Substituting $\tilde{Q}_{n}(\tau_{L_{n}}) = \tau_{L_{n}}$ into the relation for $\operatorname{tr}[\rho_{A_{n}}(X_{L_{n}} \otimes Y_{R_{n}})]$ (in both the single-sector and two-sector cases), we obtain
\begin{equation}
	\operatorname{tr}(\rho_{A_{n}} X_{L_{n}} \otimes Y_{R_{n}}) = p_{n} \operatorname{tr}_{L_{n}}\big[\tau_{L_{n}} \tilde{Q}_{n}(X_{L_{n}})\big] \operatorname{tr}_{R_{n}}(\sigma_{R_{n}} Y_{R_{n}}) = \operatorname{tr}\big[p_{n}(\tau_{L_{n}} \otimes \sigma_{R_{n}})(X_{L_{n}} \otimes Y_{R_{n}})\big].
\end{equation}
Because this holds for every $X_{L_{n}} \otimes Y_{R_{n}}$, it must be that $\rho_{A_{n}} = p_{n}(\tau_{L_{n}} \otimes \sigma_{R_{n}})$ and, therefore,
\begin{equation}
	\rho_{A} = \bigoplus_{n=1}^N p_{n}(\tau_{L_{n}} \otimes \sigma_{R_{n}}),
	\label{eqa:rhoBlockTensor}
\end{equation}
with $p_{n} > 0$, $\tau_{L_{n}}, \sigma_{R_{n}} > 0$ (because $\rho_{A_{n}} > 0$), and $\tau_{L_{n}} \in \mathcal{J}_{L_{n}}$.

\subsubsection{Fixed-point set}

Because $\mathcal{J}_{L_{n}}$ is unital and closed under the Jordan product, it contains all polynomials of $\tau_{L_{n}}$. For any finite-dimensional Hermitian matrix $\tau_{L_{n}} > 0$, any function on its spectrum agrees with its Lagrange interpolating polynomial on the eigenvalues. Therefore, $\tau_{L_{n}}^{1/2}$ and $\tau_{L_{n}}^{-1/2}$ are polynomials in $\tau_{L_{n}}$ and, thus, contained in $\mathcal{J}_{L_{n}}$. Because $\mathcal{J}_{L_{n}}$ is a complex Jordan algebra, the identity $XYX = 2X \circ (X \circ Y) - X^{2} \circ Y$ implies that $\tau_{L_{n}}^{1/2} B_{L_{n}} \tau_{L_{n}}^{1/2} \in \mathcal{J}_{L_{n}}$ for every $B_{L_{n}} \in \mathcal{J}_{L_{n}}$. Thus, $\tau_{L_{n}}^{1/2} \mathcal{J}_{L_{n}} \tau_{L_{n}}^{1/2} \subseteq \mathcal{J}_{L_{n}}$. Conversely, by the exact same argument, for any $Y_{L_{n}} \in \mathcal{J}_{L_{n}}$, the element $X_{L_{n}} \coloneq \tau_{L_{n}}^{-1/2} Y_{L_{n}} \tau_{L_{n}}^{-1/2}$ is also in $\mathcal{J}_{L_{n}}$ and $Y_{L_{n}} = \tau_{L_{n}}^{1/2} X_{L_{n}} \tau_{L_{n}}^{1/2} \in \tau_{L_{n}}^{1/2} \mathcal{J}_{L_{n}} \tau_{L_{n}}^{1/2}$. Therefore, we have shown that $\tau_{L_{n}}^{1/2} \mathcal{J}_{L_{n}} \tau_{L_{n}}^{1/2} = \mathcal{J}_{L_{n}}$. 

Taking the square root of Eq.~\eqref{eqa:rhoBlockTensor}, $\rho_{A}^{1/2} = \bigoplus_{n=1}^N \sqrt{p_{n}}(\tau_{L_{n}}^{1/2} \otimes \sigma_{R_{n}}^{1/2})$, and applying Eq.~\eqref{eqa:bijection} alongside Eq.~\eqref{eqa:structureFixedPoint} (absorbing the positive scalar $p_{n}$ and the conjugation by $\tau_{L_{n}}^{1/2}$ into the linear space $\mathcal{J}_{L_{n}}$) leads to the final result:
\begin{equation}
	\mathcal{F}(\Phi_{A}) \subseteq \bigoplus_{n=1}^N \mathcal{J}_{L_{n}} \otimes \sigma_{R_{n}},
	\label{eq:G_S33}
\end{equation}
with equality whenever $N = 1$ (or whenever no two-sector components are present), in which case $\mathcal{F}(\Phi_{A}) = \mathcal{J}_{L_1} \otimes \sigma_{R_1}$. (If a two-sector summand $\mathcal{J}_{k}$ is present on sectors $m \neq n$, Eq.~\eqref{eqa:bijection} maps $(X \otimes \mathbb{1}_{R_{m}}) \oplus (\theta(X) \otimes \mathbb{1}_{R_{n}}) \in \mathcal{J}_{k}$ to $(Y \otimes \sigma_{R_{m}}) \oplus (\tilde{\theta}(Y) \otimes \sigma_{R_{n}})$ with $Y = p_{m} \tau_{L_{m}}^{1/2} X \tau_{L_{m}}^{1/2} \in \mathcal{J}_{L_{m}}$ and $\tilde{\theta}(Y) = (p_{n} / p_{m})\tau_{L_{n}}^{1/2}\theta(\tau_{L_{m}}^{-1/2} Y \tau_{L_{m}}^{-1/2})\tau_{L_{n}}^{1/2} \in \mathcal{J}_{L_{n}}$.)

\subsection{Irreducibility of $\mathcal{A}$ for a thermal state}

Here we prove by contradiction that if $\mathcal{A} = \{\tilde{A}_{1}, \dots, \tilde{A}_{r_{AB}}\}$ is the set of local operators in the operator-Schmidt decomposition of $\rho^{\mathrm{th}}$, and subsystem $A$ possesses no non-trivial locally conserved quantities (i.e., $[X_{A} \otimes \mathbb{1}_{B}, H] = 0 \iff X_{A} = c\mathbb{1}_{A}$ for some $c \in \mathbb{C}$), then $\mathcal{A}$ is irreducible. That is, its commutant
$\mathcal{A}^{\prime} \coloneq \{X \in \mathcal{L}(\mathcal{H}_A) \, | \, [X, \tilde{A}_{k}] = 0\;\forall k={1},\dots,r_{AB}\}$ is trivial:
\begin{equation}
    \mathcal{A}^{\prime} = \mathbb{C}\mathbb{1}_A.
\end{equation}
Suppose $\mathcal{A}$ is reducible, so there exists $X_{A} \in \mathcal{A}^{\prime}$ not proportional to $\mathbb{1}_{A}$. Since $X_{A}$ commutes with every $\tilde{A}_{k}$, the operator $X_{A} \otimes \mathbb{1}_{B}$ commutes with $\rho^{\mathrm{th}}$. Because $\rho^{\mathrm{th}} > 0$ acts on a finite-dimensional Hilbert space, $H = -\beta^{-1}[\ln \rho^{\mathrm{th}} + \text{ln} [\mathrm{tr}(e^{-\beta H})]\,\mathbb{1}]$
agrees with a Lagrange interpolating polynomial in $\rho^{\mathrm{th}}$ on its finite
spectrum. Hence any (not necessarily Hermitian) operator commuting with $\rho^{\mathrm{th}}$ also commutes with $H$, giving a non-trivial locally conserved quantity $[X_{A} \otimes \mathbb{1}_{B}, H] = 0$, a contradiction. Therefore $\mathcal{A}^{\prime} = \mathbb{C}\mathbb{1}_{A}$. 

\subsection{Proof of Theorem 4}

\setcounter{theorem}{3}
\begin{theorem}[Positivity barrier]
	If subsystem $A$ possesses no non-trivial locally conserved quantities and $\mathcal{D}_{A}$ is the generator of a positive and trace-preserving integrated map $\Phi_{A} (t,t_{0}) \coloneq \mathcal{T}\exp\!\left[\int_{t_{0}}^{t} ds\,\mathcal{D}_{A}(s)\right]$ for all $t \geq t_0$, then the system cannot thermalize for any $d_{A}, d_{B} \geq 2$.	
\end{theorem}

Assume for contradiction that the system thermalizes, so in particular
$\mathcal{D}_{A}(t) \otimes \mathcal{I}_{B}(\rho^{\mathrm{th}}) = 0$ for all $t \geq t_{0}$, which implies $\mathcal{A} \subseteq \mathcal{F}(\Phi_{A} (t,t_{0}))$ for all $t \geq t_{0}$. Fix any $t \geq t_0$ and consider the orthogonal projectors $\Pi_{n}$ onto the sectors of Eq.~\eqref{eq:G_S33}. By construction, $\sum_{n=1}^{N} \Pi_{n} = \mathbb{1}_{A}$ and each $\Pi_{n}$ commutes with $\mathcal{F}(\Phi_{A}(t,t_{0}))$. Because $\mathcal{A} \subseteq \mathcal{F}(\Phi_{A}(t,t_{0}))$ and $\mathcal{A}$ is irreducible,
\begin{equation}
    \mathcal{F}(\Phi_{A}(t,t_0))^{\prime} \subseteq \mathcal{A}^{\prime} = \mathbb{C}\mathbb{1}_{A}.
\end{equation}
Consequently, there can only be a single sector $N = 1$, and Eq.~\eqref{eq:G_S33} reduces to
\begin{equation}
    \mathcal{F}(\Phi_{A}(t,t_{0})) = \mathcal{J}_{L_{1}} \otimes \sigma_{R_{1}}.
\end{equation}
If $\text{dim}(\mathcal{H}_{R_{1}}) \geq 2$, then there exists an operator $Y_{R_{1}}$ not proportional to $\mathbb{1}_{R_{1}}$ commuting with $\sigma_{R_{1}}$ (for instance, a rank-$1$ spectral projector of $\sigma_{R_{1}}$), whence $\mathbb{1}_{L_{1}} \otimes Y_{R_{1}} \in \mathcal{F}(\Phi_{A}(t,t_{0}))^{\prime}$, contradicting $\mathcal{F}(\Phi_{A}(t,t_{0}))^{\prime} = \mathbb{C}\mathbb{1}_{A}$. Thus $\text{dim}(\mathcal{H}_{R_{1}}) = 1$ and the fixed-point set reduces to a single unital complex Jordan $\ast$-algebra,
\begin{equation}
    \mathcal{F}(\Phi_{A}(t,t_{0})) = \mathcal{J}_{L_{1}} \subseteq \mathcal{L}(\mathcal{H}_{A}).
\end{equation}
Since $\mathcal{J}_{L_{1}}$ is unital, it contains $\mathbb{1}_{A}$ at every instant $t \geq t_{0}$, so $\Phi_{A}(t,t_{0})(\mathbb{1}_{A}) = \mathbb{1}_{A}$ for all $t \geq t_{0}$. Differentiating with respect to $t$ via $\frac{d}{dt}\Phi_{A}(t,t_{0}) = \mathcal{D}_{A}(t) \Phi_{A}(t,t_{0})$ yields $\mathcal{D}_{A}(t) (\mathbb{1}_{A}) = 0$ for all $t \geq t_{0}$. The global maximally mixed state $\rho_{0} \coloneq (\mathbb{1}_{A}/d_{A}) \otimes (\mathbb{1}_{B}/d_{B}) \neq \rho^{\mathrm{th}}$ is therefore an additional stationary state for all $t \geq t_{0}$, preventing thermalization.

\section{Theorem 5}

For simplicity of exposition we state Theorem 5 in a slightly different way than in the main text, but both are completely equivalent. 

Assume $\mathbb{1}_{A} \notin V_{A}$ (which in particular requires $r_{AB} = \dim V_{A} \leq d_{A}^2 - 1$). Define the Hermitian operator
\begin{equation}
    u \coloneq P_{V_{A}^{\perp}}(\mathbb{1}_{A}) \neq 0,
\end{equation}
and the traceless subspace of $V_{A}^{\perp}$,
\begin{equation}
    W_{A} \coloneq V_{A}^{\perp} \cap \{u\}^{\perp} = \{X_{A} \in V_{A}^{\perp} \, | \, \operatorname{tr}(X_{A}) = 0\}.
\end{equation}
This yields the Hilbert--Schmidt orthogonal decomposition of the operator space $\mathcal{L}(\mathcal{H}_{A}) = V_{A} \oplus \mathbb{C}u \oplus W_{A}$, with orthogonal complement $W_{A}^{\perp} = V_{A} \oplus \mathbb{C}u = V_{A} + \mathbb{C}\mathbb{1}_{A}$. Let $P_{W_{A}}$ denote the orthogonal projection onto $W_{A}$,
\begin{equation}\label{eq:PWA}
  P_{W_{A}}(X_{A}) \coloneq P_{V_{A}^{\perp}}(X_{A}) - \frac{\operatorname{tr}\!\big[P_{V_{A}^{\perp}}(X_{A})\big]}{\|u\|_{2}^{2}}\, u.
\end{equation}

\setcounter{theorem}{4}
\begin{theorem}[Non-positive escape]\label{thm:5}
    Suppose $H$ is not proportional to $\mathbb{1}$, $\beta \in \mathbb{R} \setminus \{0\}$, and $\mathbb{1}_{A} \notin V_{A}$, and let $\sigma_{A} \in V_{A}$ be any Hermitian operator satisfying $\operatorname{tr}(\sigma_{A}) = 1$ and $\operatorname{tr}(\rho_{A}^{\mathrm{th}} \sigma_{A}) > 0$ (for example, the canonical choice $\sigma_{A} \coloneq \rho_{A}^{\mathrm{th}} \in V_{A}$). For parameters $\gamma > 0$ and $\varepsilon > 0$, define the local dissipator $\mathcal{D}_{A}^{(\varepsilon)} : \mathcal{L}(\mathcal{H}_{A}) \to \mathcal{L}(\mathcal{H}_{A})$ by
    \begin{equation}\label{eq:DA_eps}
        \mathcal{D}_{A}^{(\varepsilon)}(X_{A}) \coloneq -P_{W_{A}}(X_{A}) + \varepsilon  \operatorname{tr} \!\big[P_{V_{A}^{\perp}}(X_{A})\big]\left(\sigma_{A} - \frac{u}{\|u\|_2^2}\right),
    \end{equation}
    and consider the dynamical equation
    \begin{equation}\label{eq:L_gamma_eps}
        \dot{\rho}_t = L_{\gamma, \varepsilon}(\rho_t) \coloneq - \mathrm{i} [H, \rho_t] + \gamma \, \mathcal{D}_{A}^{(\varepsilon)} \otimes \mathcal{I}_B (\rho_t).
    \end{equation}
    Then the following statements hold:
    \begin{enumerate}
        \item For every $\varepsilon > 0$, $\mathcal{D}_{A}^{(\varepsilon)}$ is a time-independent, Hermiticity-preserving, and trace-annihilating dissipator with $\ker(\mathcal{D}_{A}^{(\varepsilon)}) = V_{A}$. Consequently, $\rho^{\mathrm{th}}$ is a steady state of Eq.~\eqref{eq:L_gamma_eps} for all $\gamma, \varepsilon > 0$.
        \item Suppose that inside $W_{A}^{\perp} \otimes \mathcal{L}(\mathcal{H}_{B}) = (V_{A} + \mathbb{C}\mathbb{1}_{A}) \otimes \mathcal{L}(\mathcal{H}_B)$, the only eigenoperators of $[H, \cdot]$ are the linear combinations of $\rho^{\mathrm{th}}$ and $\mathbb{1}$; explicitly,
        \begin{equation}\label{eqa:cond_comm}
            \{H\}^{\prime} \cap \big(W_{A}^{\perp} \otimes \mathcal{L}(\mathcal{H}_B)\big) = \operatorname{span}_{\mathbb{C}}\{\rho^{\mathrm{th}}, \mathbb{1}\},
        \end{equation}
         where $\{H\}^{\prime} \coloneq \{X \in \mathcal{L}(\mathcal{H}) \, | \, [X, H] = 0\}$, and for every $\omega \in \mathbb{R} \setminus \{0\}$,
        \begin{equation}\label{eqa:cond_bohr}
            \{X \in \mathcal{L}(\mathcal{H}) \, | \, [H, X] = \omega X\} \cap \big(W_{A}^{\perp} \otimes \mathcal{L}(\mathcal{H}_B)\big) = \{0\}.
        \end{equation}
        Then, for any fixed $\gamma > 0$, there exists $\varepsilon_{0} > 0$ such that for every $\varepsilon \in (0, \varepsilon_{0})$, $\ker(L_{\gamma, \varepsilon}) = \mathbb{C}\rho^{\mathrm{th}}$ and every nonzero eigenvalue $\lambda$ of $L_{\gamma, \varepsilon}$ satisfies $\operatorname{Re}(\lambda) < 0$. In particular, for every initial state $\rho_{0}$, $\rho_{t}$ converges exponentially to $\rho^{\mathrm{th}}$ as $t \to \infty$.
    \end{enumerate}
\end{theorem}

\subsection{Proof of Theorem 5}

\subsubsection{Statement I}

First note that since $\{\tilde{A}_{k}\}_{k=1}^{r_{AB}}$ are Hermitian, for any $X_{A} \in \mathcal{L}(\mathcal{H}_{A})$ we have
\begin{equation}
  P_{V_{A}}(X_{A})^{\dagger} = \sum_{k=1}^{r_{AB}} \operatorname{tr}(\tilde{A}_{k} X_{A})^{\ast} \tilde{A}_{k}^{\dagger} = \sum_{k=1}^{r_{AB}} \operatorname{tr}(X_{A}^{\dagger} \tilde{A}_{k}) \tilde{A}_{k} = P_{V_{A}}(X_{A}^{\dagger}).
\end{equation}
Hence $P_{V_{A}^{\perp}}$ is Hermiticity-preserving, $u = P_{V_{A}^{\perp}}(\mathbb{1}_{A})$ is Hermitian, and $\operatorname{tr}[P_{V_{A}^{\perp}}(X_{A}^{\dagger})] = \operatorname{tr}[P_{V_{A}^{\perp}}(X_{A})]^*$. From Eq.~\eqref{eq:PWA} it follows that $P_{W_{A}}(X_{A}^{\dagger}) = P_{W_{A}}(X_{A})^{\dagger}$. Since $\sigma_{A}$ is Hermitian and $\varepsilon \in \mathbb{R}$, Eq.~\eqref{eq:DA_eps} gives $\mathcal{D}_{A}^{(\varepsilon)}(X_{A}^{\dagger}) = [\mathcal{D}_{A}^{(\varepsilon)}(X_{A})]^{\dagger}$.

Next, because $P_{V_{A}^{\perp}}$ is an orthogonal projection (self-adjoint and idempotent),
\begin{equation}
  \langle u, X_{A} \rangle = \langle P_{V_{A}^{\perp}}(\mathbb{1}_{A}), X_{A} \rangle = \langle \mathbb{1}_{A}, P_{V_{A}^{\perp}}(X_{A}) \rangle = \operatorname{tr}\!\big[P_{V_{A}^{\perp}}(X_{A})\big],
\end{equation}
which also confirms Eq.~\eqref{eq:PWA} and, setting $X_{A} = \mathbb{1}_{A}$, gives
\begin{equation}
  \operatorname{tr}(u) = \langle \mathbb{1}_{A}, u \rangle = \|P_{V_{A}^{\perp}}(\mathbb{1}_{A})\|_{2}^{2} = \|u\|_{2}^{2} > 0.
\end{equation}
Moreover, $\mathbb{1}_{A} = P_{V_{A}}(\mathbb{1}_{A}) + u \in V_{A} \oplus \mathbb{C}u = W_{A}^{\perp}$, so $\operatorname{tr}[P_{W_{A}}(X_{A})] = \langle \mathbb{1}_{A}, P_{W_{A}}(X_{A}) \rangle = 0$ for all $X_{A}$. Combining this with $\operatorname{tr}(\sigma_{A} - u/\|u\|_{2}^{2}) = 1 - \|u\|_{2}^{2}/\|u\|_{2}^{2} = 0$, we obtain $\operatorname{tr}[\mathcal{D}_{A}^{(\varepsilon)}(X_{A})] = 0$ for all $X_{A} \in \mathcal{L}(\mathcal{H}_{A})$.

To determine $\ker(\mathcal{D}_{A}^{(\varepsilon)})$ for $\varepsilon > 0$, note that if $X_{A} \in V_{A}$, then $P_{V_{A}^{\perp}}(X_{A}) = 0$ and $P_{W_{A}}(X_{A}) = 0$, so $\mathcal{D}_{A}^{(\varepsilon)}(X_{A}) = 0$. Conversely, suppose $\mathcal{D}_{A}^{(\varepsilon)}(X_{A}) = 0$, i.e.,
\begin{equation}
  -P_{W_{A}}(X_{A}) - \varepsilon \frac{\operatorname{tr}[P_{V_{A}^{\perp}}(X_{A})]}{\|u\|_{2}^{2}}\, u + \varepsilon \operatorname{tr}\!\big[P_{V_{A}^{\perp}}(X_{A})\big]\sigma_{A} = 0.
\end{equation}
Because the three terms belong to the mutually orthogonal subspaces $W_{A}$, $\mathbb{C}u$, and $V_{A}$, respectively, each term must vanish separately. Thus $P_{W_{A}}(X_{A}) = 0$ and $\varepsilon \operatorname{tr}[P_{V_{A}^{\perp}}(X_{A})] = 0$. Since $\varepsilon > 0$, we obtain $\operatorname{tr}[P_{V_{A}^{\perp}}(X_{A})] = 0$, and Eq.~\eqref{eq:PWA} yields $P_{V_{A}^{\perp}}(X_{A}) = 0$, i.e., $X_{A} \in V_{A}$. Hence $\ker(\mathcal{D}_{A}^{(\varepsilon)}) = V_{A}$. Since $\rho^{\mathrm{th}} \in V_{A} \otimes \mathcal{L}(\mathcal{H}_B)$ and $[H, \rho^{\mathrm{th}}] = 0$, it follows that $L_{\gamma, \varepsilon}(\rho^{\mathrm{th}}) = 0$ for all $\gamma, \varepsilon > 0$.

\subsubsection{Statement II}

Fix $\gamma > 0$ and decompose $L_{\gamma, \varepsilon} = L_{\gamma, 0} + \varepsilon \gamma L^{(1)}$, where
\begin{equation}
  L_{\gamma, 0}(X) \coloneq - \mathrm{i} [H, X] - \gamma (P_{W_{A}} \otimes \mathcal{I}_B)(X),
\end{equation}
and
\begin{equation}
  L^{(1)}(X) \coloneq \left(\sigma_{A} - \frac{u}{\|u\|_{2}^{2}}\right) \otimes \operatorname{tr}_{A}\!\big[(P_{V_{A}^{\perp}} \otimes \mathcal{I}_B)(X)\big].
\end{equation}
Note that $L^{(1)}$ equals $\big(\operatorname{tr}[P_{V_{A}^{\perp}}(\cdot)](\sigma_{A} - u/\|u\|_{2}^{2})\big) \otimes \mathcal{I}_B$, as verified directly on simple tensors $X_{A} \otimes X_B$.

Let us first look at the spectrum of $L_{\gamma, 0}$. With respect to the Hilbert--Schmidt inner product, $- \mathrm{i} [H, \cdot]$ is skew-Hermitian (so $\langle X, - \mathrm{i} [H, X]\rangle \in \mathrm{i} \mathbb{R}$) and $P_{W_{A}} \otimes \mathcal{I}_B$ is an orthogonal projection. Thus, for every $X \in \mathcal{L}(\mathcal{H})$,
\begin{equation}
    \operatorname{Re}\langle X, L_{\gamma, 0}(X) \rangle = -\gamma \|(P_{W_{A}} \otimes \mathcal{I}_B)(X)\|_{2}^{2} \leq 0.
\end{equation}
That is, $L_{\gamma, 0}$ is dissipative (its Hermitian part is negative-semidefinite). In particular, every eigenvalue $\lambda$ of $L_{\gamma, 0}$ satisfies $\operatorname{Re}(\lambda) \leq 0$. Suppose $\lambda = \mathrm{i} \omega$ with $\omega \in \mathbb{R}$ is an eigenvalue on the imaginary axis with eigenvector $X \neq 0$. Taking the real part of $\langle X, L_{\gamma, 0}(X) \rangle = \mathrm{i} \omega \|X\|_{2}^{2}$ forces $(P_{W_{A}} \otimes \mathcal{I}_B)(X) = 0$, hence $X \in W_{A}^{\perp} \otimes \mathcal{L}(\mathcal{H}_B)$ and $- \mathrm{i} [H, X] = \mathrm{i} \omega X$, i.e., $[H, X] = -\omega X$. By Eq.~\eqref{eqa:cond_bohr}, no nonzero solution exists for $\omega \neq 0$. For $\omega = 0$, Eq.~\eqref{eqa:cond_comm} gives
\begin{equation}
  \ker(L_{\gamma, 0}) = \mathcal{K} \coloneq \operatorname{span}_{\mathbb{C}}\{\rho^{\mathrm{th}}, \mathbb{1}\}.
\end{equation}
Because $\beta \neq 0$ and $H$ is not proportional to $\mathbb{1}$, $\rho^{\mathrm{th}}$ and $\mathbb{1}$ are linearly independent, so $\dim (\mathcal{K}) = 2$. Moreover, the Hilbert--Schmidt adjoint $L_{\gamma, 0}^{\dagger}(X) = \mathrm{i} [H, X] - \gamma (P_{W_{A}} \otimes \mathcal{I}_B)(X)$ satisfies the identity $\operatorname{Re}\langle X, L_{\gamma, 0}^{\dagger} (X)\rangle = -\gamma \|(P_{W_{A}} \otimes \mathcal{I}_B)(X)\|_{2}^{2} \leq 0$, giving $\ker(L_{\gamma, 0}^\dagger) = \mathcal{K}$.

To see that $\lambda = 0$ is a semisimple eigenvalue of $L_{\gamma, 0}$, suppose $L_{\gamma, 0}(Y) = X \in \mathcal{K}$. Then $\|X\|_{2}^{2} = \langle X, L_{\gamma, 0}(Y)\rangle = \langle L_{\gamma, 0}^\dagger(X), Y\rangle = 0$, so $X = 0$. Therefore $\ker(L_{\gamma, 0}) \cap \operatorname{im}(L_{\gamma, 0}) = \{0\}$ and $\operatorname{im}(L_{\gamma, 0}) = \ker(L_{\gamma, 0}^{\dagger})^{\perp} = \mathcal{K}^{\perp}$. Consequently, $\lambda = 0$ has algebraic and geometric multiplicity $2$, its Riesz spectral projection is the orthogonal projection $P_{\mathcal{K}}$ onto $\mathcal{K}$, and all remaining $d_{A}^2 d_B^2 - 2$ eigenvalues of $L_{\gamma, 0}$ lie strictly in the open left half-plane $\{\lambda \in \mathbb{C} \, | \, \operatorname{Re}(\lambda) < 0\}$.

Now we consider a first-order perturbation in $\varepsilon > 0$. Construct an orthonormal basis $\{e_1, e_2\}$ of $\mathcal{K}$ via
\begin{equation}
  e_{1} \coloneq \frac{\rho^{\mathrm{th}}}{\|\rho^{\mathrm{th}}\|_{2}}, \qquad e_{2} \coloneq \frac{v_{2}}{\|v_{2}\|_{2}}, \qquad v_{2} \coloneq \mathbb{1} - \frac{1}{\operatorname{tr}[(\rho^{\mathrm{th}})^{2}]}\,\rho^{\mathrm{th}}.
\end{equation}
Here $v_{2} \neq 0$ by linear independence of $\rho^{\mathrm{th}}$ and $\mathbb{1}$, and $\langle \rho^{\mathrm{th}}, v_{2} \rangle = \operatorname{tr}(\rho^{\mathrm{th}}) - 1 = 0$.

Since $\rho^{\mathrm{th}} \in V_{A} \otimes \mathcal{L}(\mathcal{H}_{B})$, we have $(P_{V_{A}^{\perp}} \otimes \mathcal{I}_{B})(\rho^{\mathrm{th}}) = 0$, and hence $L^{(1)}(e_1) = 0$. In the basis $\{e_1, e_2\}$, the reduced perturbation operator $P_{\mathcal{K}}L^{(1)}|_{\mathcal{K}}$ is therefore upper triangular:
\begin{equation}
    P_{\mathcal{K}}L^{(1)}|_{\mathcal{K}} \;\cong\; 
    \begin{pmatrix} 
        0 & \langle e_1, L^{(1)}(e_2) \rangle \\ 
        0 & \langle e_2, L^{(1)}(e_2) \rangle 
    \end{pmatrix},
\end{equation}
with eigenvalues $\mu_{1} = 0$ and $\mu_{2} = \langle e_{2}, L^{(1)}(e_2) \rangle$. Using $L^{(1)}(\rho^{\mathrm{th}}) = 0$ and $(P_{V_{A}^{\perp}} \otimes \mathcal{I}_{B})(\mathbb{1}) = u \otimes \mathbb{1}_B$, we compute
\begin{equation}
    L^{(1)}(v_{2}) = L^{(1)}(\mathbb{1}) = \left(\sigma_{A} - \frac{u}{\|u\|_{2}^{2}}\right) \otimes \operatorname{tr}_{A}(u \otimes \mathbb{1}_{B}) = \big(\|u\|_{2}^{2} \sigma_{A} - u\big) \otimes \mathbb{1}_{B}.
\end{equation}
Hence
\begin{equation}
  \langle \mathbb{1}, L^{(1)}(\mathbb{1}) \rangle = \operatorname{tr}[L^{(1)}(\mathbb{1})] = d_{B} \big(\|u\|_{2}^{2} \operatorname{tr}(\sigma_{A}) - \operatorname{tr}(u)\big) = 0,
\end{equation}
and, since $\rho_{A}^{\mathrm{th}} = \sum_{k=1}^{r_{AB}} \lambda_k \operatorname{tr}(B_{k}) A_{k} \in V_{A}$ is orthogonal to $u \in V_{A}^{\perp}$,
\begin{equation}
  \langle \rho^{\mathrm{th}}, L^{(1)}(\mathbb{1}) \rangle = \operatorname{tr}_{A}\!\big[\rho_{A}^{\mathrm{th}}(\|u\|_{2}^{2} \sigma_{A} - u)\big] = \|u\|_{2}^{2} \operatorname{tr}_{A}(\rho_{A}^{\mathrm{th}} \sigma_{A}).
\end{equation}
Substituting these two identities into $\mu_{2} = \|v_{2}\|_{2}^{-2} \langle v_{2}, L^{(1)}(\mathbb{1}) \rangle$ gives
\begin{equation}
    \mu_{2} = -\frac{\|u\|_{2}^{2} \operatorname{tr}_{A}(\rho_{A}^{\mathrm{th}} \sigma_{A})}{\|v_{2}\|_{2}^{2} \operatorname{tr}((\rho^{\mathrm{th}})^{2})} < 0,
\end{equation}
where strict negativity follows from $\|u\|_{2} > 0$ and $\operatorname{tr}_{A}(\rho_{A}^{\mathrm{th}} \sigma_{A}) > 0$.

Because the two eigenvalues $\mu_{1} = 0$ and $\mu_{2} < 0$ of the reduced perturbation operator $P_{\mathcal{K}}L^{(1)}|_{\mathcal{K}}$ on the semisimple zero eigenspace of $L_{\gamma, 0}$ are simple and distinct, Kato's reduction process for analytic perturbations \cite{Kato1995} rules out fractional Puiseux powers (such as $\varepsilon^{1/2}$) and guarantees that the two eigenvalues of $L_{\gamma, \varepsilon} = L_{\gamma, 0} + \varepsilon \gamma L^{(1)}$ bifurcating from $0$ vary holomorphically near $\varepsilon = 0$ with the expansions
\begin{equation}
  \lambda_{1} (\varepsilon) = 0 + O(\varepsilon^{2}), \qquad \lambda_{2} (\varepsilon) = \varepsilon \gamma \mu_{2} + O(\varepsilon^{2}) \qquad \text{for} \qquad \varepsilon \to 0^{+}.
\end{equation}
Since $L_{\gamma, \varepsilon}(\rho^{\mathrm{th}}) = 0$ for all $\varepsilon > 0$, the first branch vanishes identically ($\lambda_{1} (\varepsilon) = 0$), whereas $\operatorname{Re}[\lambda_{2} (\varepsilon)] < 0$ for all sufficiently small $\varepsilon > 0$. By continuity of the spectrum, the remaining $d_{A}^{2} d_{B}^{2} - 2$ eigenvalues also stay inside $\{\operatorname{Re}(\lambda) < 0\}$ for all $\varepsilon$ below some threshold $\varepsilon_{0} > 0$.

Finally, we show the exponential convergence in time to $\rho^{\mathrm{th}}$. For any $\varepsilon \in (0, \varepsilon_{0})$, $L_{\gamma, \varepsilon}$ has a simple zero eigenvalue with eigenvector $\rho^{\mathrm{th}}$, and all other $d_{A}^{2} d_{B}^{2} - 1$ eigenvalues have strictly negative real part. Because $L_{\gamma, \varepsilon}$ is trace-annihilating, the traceless subspace $\mathcal{L}_{0} (\mathcal{H}) \coloneq \{X \in \mathcal{L}(\mathcal{H}) \, | \, \operatorname{tr}(X) = 0\}$ is $L_{\gamma, \varepsilon}$-invariant, and $\mathcal{L}(\mathcal{H}) = \mathbb{C}\rho^{\mathrm{th}} \oplus \mathcal{L}_{0} (\mathcal{H})$ since $\operatorname{tr}(\rho^{\mathrm{th}}) = 1$. Thus the spectrum of $L_{\gamma, \varepsilon}|_{\mathcal{L}_0(\mathcal{H})}$ consists precisely of the nonzero eigenvalues of $L_{\gamma, \varepsilon}$, all of which lie in $\{\operatorname{Re}(\lambda) < 0\}$. Writing any initial state $\rho_{0}$ as $\rho_{0} = \rho^{\mathrm{th}} + \Delta_{0}$ with $\Delta_{0} \in \mathcal{L}_{0}(\mathcal{H})$, we conclude that
\begin{equation}
    \rho_{t} = \rho^{\mathrm{th}} + e^{t L_{\gamma, \varepsilon}}(\Delta_{0}) \longrightarrow \rho^{\mathrm{th}} \qquad \text{for} \qquad t \to \infty
\end{equation}
exponentially fast.

\section{Theorem 1}

\subsection{Identity Theorem for real-analytic functions}

Here we will state (but not prove) a version of the well-known Identity Theorem for analytic functions that we will use for the proof of Theorem 1 down below. To our knowledge, this version is not stated as-is anywhere, but it is rather a collection of results that can be found on standard texbooks of real analytic functions, such as in Ref.~\cite{Krantz2002}. The lemma states:

\begin{lemma}[Identity Theorem and zero locus of real-analytic functions]
    Let $U \subseteq \mathbb{R}^{N}$ be a connected open set, and let $F: U \to \mathbb{R}$ be a real-analytic function, meaning that $F$ is locally expressible as a convergent multivariable power series around every point of $U$. If $F$ is not identically zero on $U$ (i.e., there exists at least one point $x_0 \in U$ such that $F(x_0) \neq 0$), then its zero locus
    \begin{equation}
        \mathcal{Z}(F) \coloneq \{ x \in U \, | \, F(x) = 0 \}
    \end{equation}
    is a proper real-analytic subvariety of $U$. Importantly, it is closed in $U$ with empty interior (so it is nowhere dense), has $N$-dimensional Lebesgue measure zero, and integer dimension at most $N-1$.
    \label{lem:real_analytic}
\end{lemma}

\subsection{Proof of Theorem 1}

\setcounter{theorem}{0}
\begin{theorem}[Generic incompatibility]
    Except for a subset of Hamiltonians forming a proper real-analytic subvariety $\mathcal{V}$ in the space of Hermitian matrices:
    \begin{itemize}
        \item If $d_{A} \leq d_{B}$, the system cannot thermalize for any $\mathcal{D}_{A}$.
        \item If $\mathcal{D}_{A}$ is the generator of a positive and trace-preserving integrated map, the system cannot thermalize for any $d_{A}, d_{B} \geq 2$.
        \item If $d_{A} \! > \! d_{B}$, there exists a time-independent Hermiticity-preserving and trace-annihilating, albeit non-positive $\mathcal{D}_{A}$ such that the system thermalizes exponentially.
    \end{itemize}
    Importantly, the subvariety $\mathcal{V}$ is closed with empty interior (it is nowhere dense), has $d_{A}^{2} d_{B}^{2}$-dimensional Lebesgue measure zero, and real dimension at most $d_{A}^{2} d_{B}^{2} - 1$.
\end{theorem}

In this section we will use the Identity Theorem for real-analytic functions to prove Theorem 1. We will construct globally real-analytic functions on the connected real-analytic manifold $\operatorname{Herm}(\mathcal{H}) \cong \mathbb{R}^{d_{A}^{2} d_{B}^{2}}$ whose non-vanishing implies the hypotheses of Theorems~2, 4, and~5, and verify that each function is not identically zero by evaluating it on an explicit witness Hamiltonian.

First, let us fix orthonormal Hermitian bases $\{E_{i}^{A}\}_{i=1}^{d_{A}^{2}}$ of $\mathcal{L}(\mathcal{H}_{A})$ and $\{E_{j}^{B}\}_{j=1}^{d_{B}^{2}}$ of $\mathcal{L}(\mathcal{H}_{B})$ with $E_{1}^{A} = \mathbb{1}_{A} / \sqrt{d_{A}}$ and $E_{1}^{B} = \mathbb{1}_{B} / \sqrt{d_{B}}$. These are fixed and independent of the particular chosen Hamiltonian. For any $H \in \operatorname{Herm}(\mathcal{H})$, let $R(H) \coloneq e^{-\beta H}$ be the unnormalized state and define the real $d_{A}^{2} \times d_{B}^{2}$ matrix $C(H)$ by
\begin{equation}
  C_{ij}(H) \coloneq \operatorname{tr}\!\big[R(H)(E_{i}^{A} \otimes E_{j}^{B})\big].
\end{equation}
Because the matrix exponential is real-analytic, all entries of $C(H)$ are globally real-analytic functions on $\operatorname{Herm}(\mathcal{H})$, and, by definition, $r_{AB}[\rho^{\mathrm{th}}(H)] = \operatorname{rank}[C(H)]$.

\bigskip

\noindent \textbf{Setup nontriviality ($f_{\mathrm{setup}}$).}

Any $H \in \operatorname{Herm}(\mathcal{H})$ admits a unique canonical trace-orthogonal decomposition
\begin{equation}
    H = c\,\mathbb{1} + H_{A} \otimes \mathbb{1}_{B} + \mathbb{1}_{A} \otimes H_{B} + H_{AB},
\end{equation}
where $c \coloneq \operatorname{tr}(H)/(d_{A} d_{B}) \in \mathbb{R}$, $\operatorname{tr}(H_{A}) = \operatorname{tr}(H_{B}) = 0$, and $\operatorname{tr}_{A}(H_{AB}) = \operatorname{tr}_{B}(H_{AB}) = 0$. The setup nontriviality conditions require $H_{A} \neq 0$, $H_{B} \neq 0$, and $H_{AB} \neq 0$. Using this, define the real polynomial
\begin{equation}
    f_{\mathrm{setup}}(H) \coloneq \|H_{A}\|_{2}^{2} \, \|H_{B}\|_{2}^{2} \, \|H_{AB}\|_{2}^{2}.
\end{equation}
Then $f_{\mathrm{setup}}(H) \neq 0$ if and only if $H$ satisfies all setup conditions. Evaluating on the explicit witness $H_{\mathrm{setup}} \coloneq E_{2}^{A} \otimes \mathbb{1}_{B} + \mathbb{1}_{A} \otimes E_{2}^{B} + E_2^{A} \otimes E_2^{B}$ gives $f_{\mathrm{setup}}(H_{\mathrm{setup}}) = 1 > 0$, so $f_{\mathrm{setup}} \neq 0$.

\bigskip

\noindent \textbf{Dimensionality bottleneck for $d_{A} \leq d_{B}$ ($f_{\mathrm{rank}}$).}

Suppose $d_{A} \leq d_{B}$. Then $r_{AB}[\rho^{\mathrm{th}}(H)] = d_{A}^{2}$ if and only if the $d_{A}^{2} \times d_{A}^{2}$ Gram matrix $C(H) C(H)^{\mathsf{T}}$ is invertible, i.e.,
\[
  f_{\mathrm{rank}}(H) \coloneq \det\!\big[ C(H) C(H)^{\mathsf{T}} \big] \neq 0.
\]
To verify that $f_{\mathrm{rank}} \neq 0$, consider the explicit Hermitian witness $H_{1} (\varepsilon) \coloneq \varepsilon M_{1} / \beta$ with $M_{1} \coloneq \sum_{i=1}^{d_{A}^{2}} E_{i}^{A} \otimes E_{i}^{B}$ (well-defined since $d_{A}^{2} \leq d_{B}^{2}$). Expanding $e^{-\beta H_{1} (\varepsilon)} = \sqrt{d_{A} d_{B}}\, E_{1}^{A} \otimes E_{1}^{B} - \varepsilon \sum_{i=1}^{d_{A}^{2}} E_{i}^{A} \otimes E_{i}^{B} + O(\varepsilon^{2})$, the leading $d_{A}^{2} \times d_{A}^{2}$ submatrix $C_{\mathrm{sub}}(\varepsilon)$ of $C(H_{1} (\varepsilon))$ has entries
\begin{equation}
  [C_{\mathrm{sub}}(\varepsilon)]_{ij} = \sqrt{d_{A} d_{B}}\,\delta_{i1}\delta_{j1} - \varepsilon \delta_{ij} + O(\varepsilon^{2}) \qquad (1 \le i, j \le d_{A}^{2}).
\end{equation}
Factoring $(-\varepsilon)$ from rows $2, \dots, d_{A}^{2}$ gives $\det [C_{\mathrm{sub}}(\varepsilon)] = (-\varepsilon)^{d_{A}^{2} - 1}(\sqrt{d_{A} d_{B}} + O(\varepsilon)) \neq 0$ for all sufficiently small $\varepsilon > 0$. Thus $\operatorname{rank}[C(H_{1}(\varepsilon))] = d_{A}^{2}$ and $f_{\mathrm{rank}}[H_{1}(\varepsilon)] > 0$. By Theorem~2, no $H \notin \mathcal{Z}(f_{\mathrm{rank}})$ can thermalize for any $\mathcal{D}_{A}$.

\bigskip

\noindent \textbf{Absence of locally conserved quantities for all $d_{A}, d_{B} \geq 2$ ($f_{\mathrm{sym}}$).}

Let $\mathcal{L}_{0}(\mathcal{H}_{A}) \coloneq \{X_{A} \in \mathcal{L}(\mathcal{H}_{A}) \, | \, \operatorname{tr}(X_{A}) = 0\}$ be the traceless subspace of $\mathcal{L}(\mathcal{H}_{A}$, and define the linear map
\begin{equation}
  \Gamma_{H} : \mathcal{L}_{0}(\mathcal{H}_{A}) \to \mathcal{L}(\mathcal{H}), \qquad \Gamma_{H} (X_{A}) \coloneq [X_{A} \otimes \mathbb{1}_{B}, H].
\end{equation}
Subsystem $A$ possesses no nontrivial locally conserved quantities if and only if $\Gamma_H$ is injective (because $\Gamma_{H} (\mathbb{1}_{A}) = \mathbb{0}$), i.e., if and only if the $(d_{A}^{2} - 1) \times (d_{A}^{2} - 1)$ Hermitian Gram matrix $\Gamma_{H}^{\dagger} \Gamma_{H}$ satisfies
\begin{equation}
    f_{\mathrm{sym}}(H) \coloneq \det(\Gamma_{H}^{\dagger} \Gamma_{H}) \neq 0.
\end{equation}
Here $f_{\mathrm{sym}}$ is a real-valued polynomial on $\operatorname{Herm}(\mathcal{H})$. To verify $f_{\mathrm{sym}} \neq 0$, consider the explicit witness
\begin{equation}
  H_{2} \coloneq \left(\sum_{k=0}^{d_{A} - 1} k\, |k\rangle\langle k|_{A}\right) \otimes \mathbb{1}_{B} + \left(\sum_{k=0}^{d_{A} - 2} \big(|k\rangle\langle k+1|_{A} + |k+1\rangle\langle k|_{A}\big)\right) \otimes E_{2}^{B}.
\end{equation}
If $[X_{A} \otimes \mathbb{1}_{B}, H_{2}] = 0$, linear independence of $\mathbb{1}_{B}$ and $E_{2}^{B}$ forces $X_{A}$ to commute with both the diagonal operator (making $X_{A}$ diagonal in $\{|k\rangle_{A}\}$) and the nearest-neighbor hopping operator (making all diagonal entries equal), so $X_{A} \propto \mathbb{1}_{A}$. Hence $f_{\mathrm{sym}}(H_{2}) > 0$. By Theorem~4, no $H \notin \mathcal{Z}(f_{\mathrm{sym}})$ can thermalize under any local generator $\mathcal{D}_{A}(t)$ producing a positive and trace-preserving integrated map $\Phi_{A}(t, t_{0})$ for all $t \geq t_{0}$.

\bigskip

\noindent \textbf{Dynamical thermalization for $d_{A} > d_{B}$ ($F$).}

Suppose $d_{A} > d_{B} \ge 2$, and define the $d_{B}^{2} \times d_{B}^{2}$ Gram matrix $G(H) \coloneq C(H)^{\mathsf{T}} C(H)$. Now we introduce three globally real-analytic, everywhere nonnegative functions on $\operatorname{Herm}(\mathcal{H})$, one for each condition we need to check:
\begin{equation}
    \begin{aligned}
        f_{1}(H) &\coloneq \det(G(H)), \\
        f_{2}(H) &\coloneq \|\tilde{u}(H)\|_{2}^{2}, \qquad \tilde{u}(H) \coloneq \widehat{P}_{V_{A}^\perp}(H)\mathbf{1}_{A}, \\
        f_{3}(H) &\coloneq d_{A} d_{B} \operatorname{tr}\!\big[R(H)^{2}\big] - \operatorname{tr} \big[R(H)\big]^{2},
    \end{aligned}
\end{equation}
where $\widehat{P}_{V_{A}^\perp}(H) \coloneq f_{1}(H) \mathbb{1}_{d_{A}^{2}} - C(H) \operatorname{adj}[G(H)] C(H)^{\mathsf{T}}$, $\operatorname{adj}(\bullet)$ is the adjugate matrix, and $\mathbf{1}_{A} \in \mathbb{R}^{d_{A}^{2}}$ is the coordinate vector of $\mathbb{1}_{A}$ in the basis $\{E_{i}^{A}\}$. Note that $\widehat{P}_{V_{A}^\perp}(H)$ is the (rescaled) matrix representation of the orthogonal projector $P_{V_{A}^\perp}(H)$ onto $V_{A}^{\perp}(H)$, written in the orthonormal Hermitian basis $\{E_{i}^{A}\}_{i=1}^{d_{A}^{2}}$. The rescaling by $f_{1}(H)$ is needed to preserve real-analyticity whenever $C(H)$ loses rank. Set $D(H) \coloneq f_{1}(H) f_{2}(H) f_{3}(H) \geq 0$. Whenever $D(H) > 0$:
\begin{itemize}
    \item $f_{1}(H) > 0 \iff r_{AB} [\rho^{\mathrm{th}}(H)] = d_{B}^{2}$, and $P_{V_{A}^\perp}(H) = f_{1}(H)^{-1}\widehat{P}_{V_{A}^\perp}(H)$;
    \item $f_{2}(H) > 0 \iff u(H) = f_{1}(H)^{-1}\tilde{u}(H) \neq 0 \iff \mathbb{1}_{A} \notin V_{A}(H)$, and
    \begin{equation}
        f_{1} (H) f_{2} (H)\, P_{W_{A}}(H) = f_{2}(H)\widehat{P}_{V_{A}^\perp}(H) - f_{1}(H)\tilde{u}(H)\tilde{u}(H)^{\mathsf{T}};
    \end{equation}
    \item $f_{3}(H) > 0 \iff H \not\propto \mathbb{1}$ (since $f_{3}(H)$ is the $2 \times 2$ Gram determinant of $\{R(H), \mathbb{1}\}$), and letting $B_{\mathcal{K}}(H) \coloneq [r(H)\;\; \mathbf{1}]$ be the coordinate matrix of $\{R(H), \mathbb{1}\}$ in $\{E_{i}^{A} \otimes E_{j}^{B}\}$ with Gram matrix $M_{\mathcal{K}}(H) \coloneq B_{\mathcal{K}}(H)^{\mathsf{T}} B_{\mathcal{K}}(H)$, we have
    \begin{equation}
        f_{3}(H)\, P_{\mathcal{K}}(H) = B_{\mathcal{K}}(H) \operatorname{adj}\!\big[M_{\mathcal{K}}(H)\big] B_{\mathcal{K}}(H)^{\mathsf{T}}.
    \end{equation}
\end{itemize}
Note that both $f_{1}(H) f_{2}(H) P_{W_{A}}(H)$ and $f_{3}(H) P_{\mathcal{K}}(H)$ extend to globally real-analytic matrix-valued functions on all of $\operatorname{Herm}(\mathcal{H})$. For $D(H) > 0$, define the auxiliary superoperator on $\mathcal{L}(\mathcal{H})$:
\begin{equation}
  \widetilde{L}(H) \coloneq - \mathrm{i} [H, \bullet] - P_{W_{A}(H)} \otimes \mathcal{I}_{B} - P_{\mathcal{K}(H)}.
\end{equation}
Because $\mathcal{K}(H) = \operatorname{span}_{\mathbb{C}}\{R(H), \mathbb{1}\}$ lies in $\ker[L_{1, 0}(H)] \cap \ker[L_{1, 0}(H)^{\dagger}]$, $\widetilde{L}(H)$ leaves both $\mathcal{K}(H)$ and $\mathcal{K}^{\perp}(H)$ invariant, acting as $-\mathcal{I}_{\mathcal{K}(H)}$ on $\mathcal{K}(H)$ and as $L_{1, 0}(H)$ on $\mathcal{K}^\perp(H)$. Furthermore:
\begin{enumerate}
  \item[(a)] $\widetilde{L}(H)$ is Hermiticity-preserving, so its spectrum $\sigma [\widetilde{L}(H)]$ is closed under complex conjugation ($\lambda \in \sigma[\widetilde{L}(H)] \implies \bar{\lambda} \in \sigma[\widetilde{L}(H)]$).
  \item[(b)] For every $X \in \mathcal{L}(\mathcal{H})$, $\operatorname{Re}\langle X, \widetilde{L}(H)(X) \rangle = -\|(P_{W_{A}(H)} \otimes \mathcal{I}_{B})(X)\|_{2}^{2} - \|P_{\mathcal{K}(H)}(X)\|_{2}^{2} \leq 0$, so every $\lambda \in \sigma[\widetilde{L}(H)]$ satisfies $\operatorname{Re}(\lambda) \leq 0$.
\end{enumerate}
Consider the sum $\widetilde{L}(H) \otimes \mathcal{I} + \mathcal{I} \otimes \widetilde{L}(H)$, whose eigenvalues are $\{\lambda_{j} + \lambda_{k} \, | \, \lambda_{j}, \lambda_{k} \in \sigma[\widetilde{L}(H)]\}$. By~(b), $\lambda_{j} + \lambda_{k} = 0$ forces $\operatorname{Re}(\lambda_{j}) = \operatorname{Re}(\lambda_k) = 0$; conversely, by~(a), any imaginary-axis eigenvalue $\lambda_{j} = \mathrm{i} \omega$ pairs with $\lambda_{k} = \bar{\lambda}_{j} = -\mathrm{i} \omega$ to satisfy $\lambda_{j} + \lambda_{k} = 0$. Therefore,
\begin{equation}
  \det\!\big[\widetilde{L}(H) \otimes \mathcal{I} + \mathcal{I} \otimes \widetilde{L}(H)\big] \neq 0 \;\iff\; \sigma[\widetilde{L}(H)] \subset \{\operatorname{Re}(\lambda) < 0\}.
\end{equation}

We now verify that $\sigma[\widetilde{L}(H)] \subset \{\operatorname{Re}(\lambda) < 0\}$ holds if and only if $H$ satisfies both hypotheses in Statement II of Theorem 5 (Eqs.~\eqref{eqa:cond_comm} and \eqref{eqa:cond_bohr}). The ``if'' direction was established in the proof of Statement~II of Theorem~5. For the ``only if'' direction, suppose $\sigma[\widetilde{L}(H)] \subset \{\operatorname{Re}(\lambda) < 0\}$, so $L_{1, 0}(H)|_{\mathcal{K}^{\perp}(H)}$ has no eigenvalues on $\mathrm{i} \mathbb{R}$. Because $\mathcal{K}(H) \subseteq \{H\}^{\prime} \cap (W_{A}^{\perp}(H) \otimes \mathcal{L}(\mathcal{H}_{B})) \subseteq \ker(L_{1, 0}(H))$, if~\eqref{eqa:cond_comm} failed there would exist $X \in \{H\}^{\prime} \cap (W_{A}^\perp(H) \otimes \mathcal{L}(\mathcal{H}_{B}))$ outside $\mathcal{K}(H)$. Then, $X^{\prime} \coloneq X - P_{\mathcal{K}(H)}(X) \neq 0$ would lie in $\mathcal{K}^{\perp}(H) \cap \ker(L_{1, 0}(H))$, contradicting $0 \notin \sigma[\widetilde{L}(H)]$. Likewise, if~\eqref{eqa:cond_bohr} failed, there would exist $\omega \in \mathbb{R} \setminus \{0\}$ and nonzero $X \in W_{A}^{\perp}(H) \otimes \mathcal{L}(\mathcal{H}_{B})$ with $[H, X] = \omega X$, so $L_{1, 0}(H)(X) = - \mathrm{i} \omega X$. Since $L_{1, 0}(H)^\dagger(\mathcal{K}(H)) = \{0\}$, every $Z \in \mathcal{K}(H)$ satisfies $-\mathrm{i}\omega \langle Z, X \rangle = \langle Z, L_{1, 0}(H)(X) \rangle = \langle L_{1, 0}(H)^\dagger(Z), X \rangle = 0$, forcing $X \in \mathcal{K}(H)^\perp$ and hence $-\mathrm{i} \omega \in \sigma[\widetilde{L}(H)]$, a contradiction.

Now define the globally real-analytic superoperator $\widehat{L}(H)$ on $\operatorname{Herm}(\mathcal{H})$ by clearing (possibly divergent) denominators:
\begin{equation}
  \widehat{L}(H) \coloneq - \mathrm{i} D(H)[H, \bullet] - f_{3}(H)\big(f_{1}(H) f_{2}(H) P_{W_{A}}(H)\big) \otimes \mathcal{I}_{B} - f_{1}(H) f_{2}(H)\big(f_{3}(H) P_{\mathcal{K}}(H)\big),
\end{equation}
which satisfies $\widehat{L}(H) = D(H)\widetilde{L}(H)$ whenever $D(H) > 0$. Because $-\mathrm{i}[H, \bullet]$, $P_{W_{A}(H)} \otimes \mathcal{I}_{B}$, and $P_{\mathcal{K}(H)}$ are all Hermiticity-preserving, every matrix entry of $\widehat{L}(H)$ in the orthonormal Hermitian basis $\{E_{i}^{A} \otimes E_{j}^{B}\}$ is a real-valued, globally real-analytic function of $H$. Finally, set
\begin{equation}
    F(H) \coloneq D(H)\, \det\!\big[\widehat{L}(H) \otimes \mathcal{I} + \mathcal{I} \otimes \widehat{L}(H)\big].
\end{equation}
Then $F : \operatorname{Herm}(\mathcal{H}) \to \mathbb{R}$ is globally real-analytic, and the explicit prefactor $D(H)$ ensures directly that $F(H) \neq 0$ implies both $D(H) > 0$ (so $\mathbb{1}_{A} \notin V_{A}(H)$ and $r_{AB} = d_{B}^{2}$) and $\det[\widetilde{L}(H) \otimes \mathcal{I} + \mathcal{I} \otimes \widetilde{L}(H)] = D(H)^{-d_{A}^4 d_{B}^4} \det[\widehat{L}(H) \otimes \mathcal{I} + \mathcal{I} \otimes \widehat{L}(H)] \neq 0$. Whenever $F(H) \neq 0$, Theorem~5 therefore guarantees a time-independent, Hermiticity-preserving, and trace-annihilating local dissipator $\mathcal{D}_{A}^{(\varepsilon)}$ that dynamically thermalizes $H$. Below we will construct a witness Hamiltonian $H_{0}$ satisfying $D(H_{0}) > 0$ and Eqs.~\eqref{eqa:cond_comm} and \eqref{eqa:cond_bohr}, giving $F(H_{0}) \neq 0$.

\bigskip

\noindent \textbf{The real-analytic subvariety $\mathcal{V}$.}

Define the single globally real-analytic function $\Psi : \operatorname{Herm}(\mathcal{H}) \to \mathbb{R}$ by
\begin{equation}
    \Psi(H) \coloneq 
    \begin{cases}
        f_{\mathrm{setup}}(H)\, f_{\mathrm{rank}}(H)\, f_{\mathrm{sym}}(H), & \text{if } d_{A} \le d_{B}, \\[0.3em]
        f_{\mathrm{setup}}(H)\, f_{\mathrm{sym}}(H)\, F(H), & \text{if } d_{A} > d_{B},
  \end{cases}
\end{equation}
and set $\mathcal{V} \coloneq \mathcal{Z}(\Psi) = \{H \in \operatorname{Herm}(\mathcal{H}) \mid \Psi(H) = 0\}$. Because each factor is a non-identically-zero real-analytic function on the connected domain $\operatorname{Herm}(\mathcal{H}) \cong \mathbb{R}^{d_{A}^{2} d_{B}^{2}}$, their product $\Psi$ is not identically zero (since the ring of real-analytic functions on a connected domain is an integral domain). Applying Lemma~\ref{lem:real_analytic} with $U = \operatorname{Herm}(\mathcal{H})$ and $N = d_{A}^{2} d_{B}^{2}$, we conclude that $\mathcal{V}$ is a proper real-analytic subvariety of $\operatorname{Herm}(\mathcal{H})$, closed with empty interior (nowhere dense), of $d_{A}^{2} d_{B}^{2}$-dimensional Lebesgue measure zero, and of real dimension at most $d_{A}^{2} d_{B}^{2} - 1$. Every $H \in \operatorname{Herm}(\mathcal{H}) \setminus \mathcal{V}$ satisfies all setup assumptions and all three statements of Theorem~1.

\bigskip

\noindent \textbf{Remark (Submanifolds and temperature dependence).}

Because the defining function $\Psi(H,\beta)$ is globally real-analytic on $\mathrm{Herm}(\mathcal{H}) \times \mathbb{R}$ (with no division by $\beta$), Lemma~\ref{lem:real_analytic} yields two immediate corollaries: (i) for any connected real-analytic submanifold $\mathcal{M} \subseteq \operatorname{Herm}(\mathcal{H})$ and fixed $\beta\neq 0$, either $\mathcal{M} \subseteq \mathcal{V}$ or $\mathcal{V} \cap \mathcal{M}$ is a proper real-analytic subvariety of $\mathcal{M}$ (closed, nowhere dense, and of measure zero in $\mathcal{M}$); and (ii) for any fixed $H \in \mathrm{Herm} (\mathcal{H})$ that avoids $\mathcal{V}$ at even a single $\beta_0 \in \mathbb{R} \setminus\{0\}$, the map $\beta \mapsto \Psi(H,\beta)$ is not identically zero on $\mathbb{R}$, so its zeros form a discrete subset of $\mathbb{R}$ (finite on every compact interval). Similarly, any real-analytic one-parameter curve $\lambda \mapsto  H(\lambda)$ either lies entirely in $\mathcal{V}$ or intersects $\mathcal{V}$ only at isolated values of $\lambda$.

\subsubsection{Witness Hamiltonian}

To verify that the real-analytic condition governing Theorem~5 does not vanish identically when $d_{A} > d_{B} \ge 2$, we will now construct an explicit analytical witness Hamiltonian $H_{0}$ valid for every dimension pair $d_{A} > d_{B} \ge 2$.

Let $\{|i\rangle_{A}\}_{i=0}^{d_{A}-1}$ and $\{|j\rangle_{B}\}_{j=0}^{d_{B}-1}$ be the computational orthonormal bases of $\mathcal{H}_{A}$ and $\mathcal{H}_{B}$, and let $\{B_{1}, \dots, B_{d_{B}^{2} - 1}\}$ be an orthonormal basis of traceless Hermitian operators on $\mathcal{H}_{B}$. For $\delta > 0$, define the Hermitian operator
\begin{equation}\label{eq:M_delta}
  M(\delta) \coloneq M_{0} \otimes \mathbb{I}_{B} + \delta \sum_{\alpha=1}^{d_{B}^{2} - 1} M_{\alpha} \otimes B_{\alpha}, \qquad M_{\alpha} \coloneq D_{\alpha} + O_{\alpha},
\end{equation}
via the following components:
\begin{enumerate}
    \item[(a)] \emph{Local diagonal term $M_{0}$:}
    \begin{equation}
        M_{0} \coloneq \sum_{i=0}^{d_{A} - 1} a_{i}\, |i\rangle\langle i|_{A}, \qquad a_{i} \coloneq 3^i.
    \end{equation}

    \item[(b)] \emph{Diagonal terms $D_1, \dots, D_{d_{B}^{2} - 1}$:} For each $0 \leq i < d_{A}$ and $0 \leq j < d_{B}$, define the mean-shifted base-$3$ powers
    \begin{equation}
        \mu_{i, j} \coloneq 3^{i d_{B} + j} - \frac{1}{d_{B}}\sum_{r=0}^{d_{B} - 1} 3^{i d_{B} + r},
    \end{equation}
    which satisfy $\sum_{j=0}^{d_{B} - 1} \mu_{i, j} = 0$. For each $i$, define a traceless Hermitian matrix $T_{i} \coloneq \sum_{j=0}^{d_{B} - 1} \mu_{i, j} |v_{i, j}\rangle\langle v_{i, j}|_{B}$ using orthonormal bases $\{|v_{i, j}\rangle_{B}\}_{j=0}^{d_{B} - 1}$ of $\mathcal{H}_{B}$ chosen as follows:
    \begin{itemize}
        \item If $(d_{A}, d_{B}) = (3, 2)$: choose $\{|v_{0, j}\rangle_{B}\}$, $\{|v_{1, j}\rangle_{B}\}$, and $\{|v_{2, j}\rangle_{B}\}$ to be the eigenbases of the usual Pauli matrices $\sigma_{z}$, $\sigma_{x}$, and $\sigma_{y}$, respectively.
        \item If $d_{A} \geq 4$: set $|v_{i, j}\rangle_{B} \coloneq |j\rangle_{B}$ (computational basis) for $i \in \{0, 2\}$ and all $i \ge 4$, and set $|v_{i, j}\rangle_{B} \coloneq \frac{1}{\sqrt{d_{B}}}\sum_{r=0}^{d_{B} - 1} e^{2\pi i j r / d_{B}} |r\rangle_{B}$ (discrete Fourier basis) for $i \in \{1, 3\}$.
    \end{itemize}
    Expand $T_{i} = \sum_{\alpha=1}^{d_{B}^{2} - 1} t_{i, \alpha} B_{\alpha}$ with $t_{i, \alpha} \coloneq \operatorname{tr}(B_{\alpha} T_{i}) \in \mathbb{R}$, and define
    \begin{equation}
        D_{\alpha} \coloneq \sum_{i=0}^{d_{A} - 1} t_{i, \alpha}\, |i\rangle\langle i|_{A}.
    \end{equation}
  
    \item[(c)] \emph{Off-diagonal Hermitian terms $O_{1}, \dots, O_{d_{B}^{2} - 1}$:} For $0 \leq i < j \leq d_{A} - 1$, let $E_{ij}^{+} \coloneq |i\rangle\langle j|_{A} + |j\rangle\langle i|_{A}$ and $E_{ij}^{-} \coloneq \mathrm{i}(|i\rangle\langle j|_{A} - |j\rangle\langle i|_{A})$. Define
    \begin{equation}
        O_{1} \coloneq \sum_{k=0}^{d_{A} - 2} E_{k, k+1}^{-},
    \end{equation}
    and consider the finite collection of off-diagonal Hermitian operators
    \begin{equation}
        \mathcal{B}_{\mathrm{off}} \coloneq \{O_1\} \;\cup\; \{E_{ij}^- \, | \, 0 \leq i < j < d_{A},\; (i, j) \neq (0, 1)\} \;\cup\; \{E_{ij}^{+} - E_{01}^{+} \, | \, 0 \leq i < j < d_{A},\; (i, j) \neq (0, 1)\}.
    \end{equation}
    Since $|\mathcal{B}_{\mathrm{off}}| = d_{A}(d_{A} - 1) - 1 \geq (d_{B} + 1)d_{B} - 1 = d_{B}^{2} + d_{B} - 1 > d_{B}^{2} - 1$, select $O_{2}, \dots, O_{d_{B}^{2} - 1}$ to be any $d_{B}^{2} - 2$ distinct elements of $\mathcal{B}_{\mathrm{off}} \setminus \{O_{1}\}$.
\end{enumerate}
Finally, for $\delta > 0$ and $\varepsilon > 0$, define the witness Hamiltonian
\begin{equation}\label{eq:H0_witness}
    H_{0}(\delta, \varepsilon) \coloneq \frac{\varepsilon}{\beta}\, M(\delta).
\end{equation}
We now show that $H_{0}$ satisfies the hypotheses of Theorem~5: 

\begin{proposition}\label{prop:witness}
For every $d_{A} > d_{B} \geq 2$ and $\beta \in \mathbb{R} \setminus \{0\}$, there exists $\delta_{\ast} > 0$ such that for any fixed $\delta \in (0, \delta_{\ast})$, there exists $\varepsilon_{\ast}(\delta) > 0$ such that for all $\varepsilon \in (0, \varepsilon_{\ast}(\delta))$, the Hermitian operator $H_{0} \coloneq H_{0}(\delta, \varepsilon)$ satisfies all setup assumptions, has no nontrivial locally conserved quantities on $A$, satisfies $r_{AB}(\rho^{\mathrm{th}}) = d_{B}^{2}$ and $\mathbb{1}_{A} \notin V_{A}$, and satisfies:
\begin{equation}
    \begin{aligned}
      \{H_{0}\}^{\prime} \cap \big(W_{A}^{\perp} \otimes \mathcal{L}(\mathcal{H}_{B})\big) &= \operatorname{span}_{\mathbb{C}}\{\rho^{\mathrm{th}}, \mathbb{1}\} \\
      \{X \in \mathcal{L}(\mathcal{H}) \, | \, [H_{0}, X] = \omega X\} \cap \big(W_{A}^\perp \otimes \mathcal{L}(\mathcal{H}_{B})\big) &= \{0\} \qquad \forall \omega \in \mathbb{R} \setminus \{0\}. 
    \end{aligned}
\end{equation}
\end{proposition}

The proof consists of several steps. Let us define the $\delta$-independent subspace $S_{0} \coloneq \operatorname{span}_{\mathbb{C}}\{\mathbb{1}_{A}, M_{0}, M_{1}, \dots, M_{d_{B}^{2} - 1}\} \subset \mathcal{L}(\mathcal{H}_{A})$, and let $\mathcal{D}_{A}^{\mathrm{diag}} \subset \mathcal{L}(\mathcal{H}_{A})$ denote the space of matrices diagonal in $\{|i\rangle_{A}\}$. First, we show that $\mathcal{B}_{\mathrm{off}}$ is linearly independent over $\mathbb{C}$. Suppose
\begin{equation}
    c_{01} O_{1} + \sum_{(i, j) \neq (0, 1)} c_{ij} E_{ij}^{-} + \sum_{(i, j) \neq (0, 1)} d_{ij} (E_{ij}^{+} - E_{01}^{+}) = 0
\end{equation}
for $c_{ij}, d_{ij} \in \mathbb{C}$. Taking the transpose separates this identity into its symmetric and skew-symmetric parts. The symmetric part reads $\sum_{(i, j) \neq (0, 1)} d_{ij}(E_{ij}^{+} - E_{01}^{+}) = 0$. Inspecting the $(i, j)$ matrix entry for each $(i, j) \neq (0, 1)$ gives $d_{ij} = 0$. The skew-symmetric part reads $c_{01} O_1 + \sum_{(i, j) \neq (0, 1)} c_{ij} E_{ij}^{-} = 0$. Inspecting the $(0, 1)$ entry gives $\mathrm{i} c_{01} = 0$, hence $c_{01} = 0$, after which each $(i, j)$ entry gives $\mathrm{i} c_{ij} = 0$, hence $c_{ij} = 0$. In particular, $\{O_1, \dots, O_{d_{B}^{2} - 1}\}$ are linearly independent. From this we deduce five consequences that will be useful later on:
\begin{enumerate}
    \item[1.] \emph{Basis of $S_{0}$:} If $c^{\prime} \mathbb{1}_{A} + c_{0} M_{0} + \sum_{\alpha=1}^{d_{B}^{2} - 1} c_{\alpha} (D_{\alpha} + O_{\alpha}) = 0$, taking the off-diagonal part forces $\sum_{\alpha} c_{\alpha} O_{\alpha} = 0$, so $c_{1} = \dots = c_{d_{B}^{2} - 1} = 0$; then $c^{\prime} \mathbb{1}_{A} + c_{0} M_{0} = 0$ forces $c^{\prime} = c_{0} = 0$ since $M_{0}$ has distinct eigenvalues. Thus $\dim S_{0} = d_{B}^{2} + 1$.
    
    \item[2.] \emph{Diagonal intersection:} The same off-diagonal projection yields $S_{0} \cap \mathcal{D}_{A}^{\mathrm{diag}} = \operatorname{span}_{\mathbb{C}}\{\mathbb{1}_{A}, M_{0}\}$.
    
    \item[3.] \emph{Exclusion of all matrix units $|i\rangle\langle i^{\prime}|_{A} \notin S_{0}$:} If $i = i^{\prime}$,$|i\rangle\langle i|_{A} \in S_{0} \cap \mathcal{D}_{A}^{\mathrm{diag}} = \operatorname{span}\{\mathbb{I}_{A}, M_{0}\}$ requires $c^{\prime} + c_{0} a_{k} = 0$ for all $k \neq i$. Since $d_{A} \geq 3$, there are at least two distinct indices $k_{1}, k_{2} \neq i$ with $a_{k_{1}} \neq a_{k_{2}}$, forcing $c^{\prime} = c_{0} = 0$, a contradiction. If $i \neq i^{\prime}$, define the linear functional $\ell(O) \coloneq \sum_{r \neq s} O_{rs}$ on off-diagonal matrices. Every element of $\mathcal{B}_{\mathrm{off}}$ satisfies $\ell(O_{\alpha}) = 0$ (as $\ell(E_{rs}^-) = \mathrm{i} - \mathrm{i} = 0$ and $\ell(E_{rs}^{+} - E_{01}^{+}) = 2 - 2 = 0$), whereas $\ell(|i\rangle\langle i^{\prime}|_{A}) = 1 \neq 0$. Taking the off-diagonal part of $|i\rangle\langle i^{\prime}|_{A} \in S_{0}$ and applying $\ell$ yields the contradiction $1 = 0$.
    
    \item[4.] \emph{No locally conserved quantities on $A$:} For any $\delta > 0$, if $[X_{A} \otimes \mathbb{1}_{B}, M(\delta)] = 0$, comparing coefficients of $\mathbb{1}_{B}$ and $B_{1}$ yields $[X_{A}, M_{0}] = 0$ and $[X_{A}, D_{1} + O_{1}] = 0$. Because $M_{0}$ has simple spectrum, $X_{A} = \sum_{k} x_{k} |k\rangle\langle k|_{A}$ is diagonal. Then $[X_{A}, O_1] = 0$ gives $\mathrm{i}(x_{k} - x_{k+1}) = 0$ for all $0 \leq k \leq d_{A} - 2$, so $X_{A} \propto \mathbb{1}_{A}$.
    
    \item[5.] \emph{Setup nontriviality:} In the canonical trace-orthogonal decomposition of $M(\delta)$, since each $B_{\alpha}$ is traceless and each $O_{\alpha}$ is off-diagonal (hence traceless), the traceless local $A$-part is $M_{0} - \operatorname{tr}(M_{0}) \mathbb{1}_{A} / d_{A} \neq 0$ (as $M_{0}$ has distinct eigenvalues). The traceless local $B$-part is $\delta \sum_{\alpha=1}^{d_{B}^{2}-1} \operatorname{tr}(D_{\alpha}) B_{\alpha} / d_{A} = \delta \sum_{i=0}^{d_{A}-1} T_{i} / d_{A}$. Because $\mu_{i, j} = 3^{i d_{B}}\mu_{0, j}$ implies $\|T_{i}\|_{2} = 3^{i d_{B}}\|T_{0}\|_{2}$ with $\|T_{0}\|_{2} > 0$ and $3^{d_{B}} \geq 9$, the reverse triangle inequality gives
    \begin{equation}
        \left\|\sum_{i=0}^{d_{A} - 1} T_{i}\right\|_{2} \geq \|T_{d_{A} - 1}\|_{2} - \sum_{i=0}^{d_{A} - 2} \|T_{i}\|_{2} = \|T_{0}\|_{2} \left(3^{(d_{A} - 1)d_{B}} - \frac{3^{(d_{A} - 1)d_{B}} - 1}{3^{d_{B}} - 1}\right) > 0,
    \end{equation}
    so the local $B$-part is nonzero. Finally, the trace-orthogonal interaction part is $\delta\sum_{\alpha=1}^{d_{B}^{2}-1} [ M_{\alpha} - \operatorname{tr}(D_{\alpha}) \mathbb{1}_{A} / d_{A}] \otimes B_{\alpha}$ and it is nonzero because $\{B_{\alpha}\}$ are linearly independent and the coefficient of $B_{1}$ has nonzero off-diagonal part $O_{1} \neq 0$.
\end{enumerate}

Now let us look at the spectrum and eigenoperators of $[M(\delta), \bullet]$ for small $\delta > 0$. First observe the Sidon property \cite{OBryant2004} for the eigenvalues of $M_{0}$: for integers $m > m^{\prime} \geq 0$ and $n > n^{\prime} \geq 0$, if $3^{m} - 3^{m^{\prime}} = 3^n - 3^{n^{\prime}}$ then $(m, m^{\prime}) = (n, n^{\prime})$ (indeed, if $m > n$, then $3^{m} - 3^{m^{\prime}} \geq 2 \cdot 3^{m-1} \geq 2 \cdot 3^{n} > 3^{n} - 3^{n^{\prime}}$, a contradiction). For arbitrary pairs with $m \neq m^{\prime}$ and $n \neq n^{\prime}$, the sign of $3^{m} - 3^{m^{\prime}}$ matches the sign of $m - m^{\prime}$. Hence $3^{m} - 3^{m^{\prime}} = 3^{n} - 3^{n^{\prime}}$ forces both differences to share the same sign, and negating both sides when $m < m^{\prime}$ reduces directly to the positive case, yielding $(m, m^{\prime}) = (n, n^{\prime})$. Thus all nonzero differences $3^{m} - 3^{m^{\prime}}$ ($m \neq m^{\prime}$) are pairwise distinct.

Write $M(\delta) = M_{0} \otimes \mathbb{1}_{B} + \delta V$, where $V \coloneq \sum_{\alpha=1}^{d_{B}^{2} - 1} M_{\alpha} \otimes B_{\alpha}$. In each $d_{B}$-fold degenerate eigenspace $|i\rangle_{A} \otimes \mathcal{H}_{B}$ of $M_{0} \otimes \mathbb{1}_{B}$, the projected perturbation is $\langle i | V | i \rangle_{A} = \sum_{\alpha=1}^{d_{B}^{2} - 1} t_{i, \alpha} B_{\alpha} = T_{i}$, which has simple eigenvalues $\mu_{i, 0}, \dots, \mu_{i, d_{B} - 1}$ and orthonormal eigenvectors $|v_{i, j}\rangle_{B}$. By Rellich's theorem for analytic Hermitian families \cite{Parusinski2023}, the degeneracies split completely at first order in $\delta$, and the eigenvalues and orthonormal eigenvectors of $M(\delta)$ admit real-analytic expansions near $\delta = 0$:
\begin{equation}
  E_{i, j}(\delta) = a_{i} + \delta \mu_{i, j} + O(\delta^{2}), \qquad |\psi_{i, j}(\delta)\rangle = |i\rangle_{A} \otimes |v_{i, j}\rangle_{B} + O(\delta).
\end{equation}
For any two distinct pairs $(i, j) \neq (i^{\prime}, j^{\prime})$, either $a_{i} \neq a_{i^{\prime}}$ or $i = i^{\prime}$ and $\mu_{i, j} \neq \mu_{i, j^{\prime}}$, so all eigenvalues of $M(\delta)$ are simple for small $\delta > 0$. Likewise, for any two distinct ordered pairs $((i, j), (i^{\prime}, j^{\prime})) \neq ((k, l), (k^{\prime}, l^{\prime}))$ with $(i, j) \neq (i^{\prime}, j^{\prime})$ and $(k, l) \neq (k^{\prime}, l^{\prime})$, expand the difference of Bohr frequencies:
\begin{equation}
    \Delta(\delta) \coloneq \big[E_{i, j}(\delta) - E_{i^{\prime}, j^{\prime}}(\delta)\big] - \big[E_{k, l}(\delta) - E_{k^{\prime}, l^{\prime}}(\delta)\big] = \Delta_{0} + \delta \Delta_{1} + O(\delta^{2}),
\end{equation}
where $\Delta_{0} = (a_{i} - a_{i^{\prime}}) - (a_k - a_{k^{\prime}})$ and $\Delta_{1} = (\mu_{i, j} - \mu_{i^{\prime}, j^{\prime}}) - (\mu_{k, l} - \mu_{k^{\prime}, l^{\prime}})$. If $\Delta_{0} = 0$:
\begin{itemize}
    \item \emph{Case $i \neq i^{\prime}$:} By the Sidon property for $a_r = 3^r$, $a_{i} - a_{i^{\prime}} = a_k - a_{k^{\prime}}$ forces $(k, k^{\prime}) = (i, i^{\prime})$, so $(j, j^{\prime}) \neq (l, l^{\prime})$. The mean shifts inside $\mu_{i, j} - \mu_{i, l}$ and $\mu_{i^{\prime}, j^{\prime}} - \mu_{i^{\prime}, l^{\prime}}$ cancel, leaving
    \begin{equation}
        \Delta_{1} = \big(3^{i d_{B} + j} - 3^{i d_{B} + l}\big) - \big(3^{i^{\prime} d_{B} + j^{\prime}} - 3^{i^{\prime} d_{B} + l^{\prime}}\big).
    \end{equation}
    If $j = l$ (so $j^{\prime} \neq l^{\prime}$) or $j^{\prime} = l^{\prime}$ (so $j \neq l$), $\Delta_{1} \neq 0$ immediately. If $j \neq l$ and $j^{\prime} \neq l^{\prime}$, then $\{i d_{B} + j, i d_{B} + l\} \cap \{i^{\prime} d_{B} + j^{\prime}, i^{\prime} d_{B} + l^{\prime}\} = \emptyset$ (as $i \neq i^{\prime}$), so $\Delta_{1} \neq 0$ by the Sidon property.
    
    \item \emph{Case $i = i^{\prime}$:} Then $\Delta_{0} = 0$ forces $k = k^{\prime}$, with $j \neq j^{\prime}$, $l \neq l^{\prime}$, and $(i d_{B} + j, i d_{B} + j^{\prime}) \neq (k d_{B} + l, k d_{B} + l^{\prime})$. Again the mean shifts cancel, giving $\Delta_{1} = (3^{i d_{B} + j} - 3^{i d_{B} + j^{\prime}}) - (3^{k d_{B} + l} - 3^{k d_{B} + l^{\prime}}) \neq 0$ by the Sidon property.
\end{itemize}
Hence there exists $\delta_{1} > 0$ such that for all $\delta \in (0, \delta_{1})$, all eigenvalues and all nonzero Bohr frequencies of $M(\delta)$ are simple. Consequently, for $\delta \in (0, \delta_{1})$, every nonzero-frequency eigenspace $\mathcal{E}_\omega(M(\delta)) \coloneq \{X \, | \, [M(\delta), X] = \omega X\}$ ($\omega \neq 0$) is spanned by a single rank-one transition operator $E_{(i, j), (i^{\prime}, j^{\prime})}(\delta) \coloneq |\psi_{i, j}(\delta)\rangle\langle\psi_{i^{\prime}, j^{\prime}}(\delta)|$ with $(i, j) \neq (i^{\prime}, j^{\prime})$. As $\delta \to 0^{+}$,
\begin{equation}
    (P_{S_{0}^{\perp}} \otimes \mathcal{I}_{B})\big(E_{(i, j), (i^{\prime}, j^{\prime})}(\delta)\big) \longrightarrow P_{S_{0}^{\perp}}(|i\rangle\langle i^{\prime}|_{A}) \otimes |v_{i, j}\rangle\langle v_{i^{\prime}, j^{\prime}}|_{B} \neq 0,
\end{equation}
because $|i\rangle\langle i^{\prime}|_{A} \notin S_{0}$ by the results above. By continuity, there exists $\delta_{2} \in (0, \delta_{1}]$ such that for all $\delta \in (0, \delta_{2})$ and every $\omega \neq 0$,
\begin{equation}\label{eq:bohr_S0}
    \mathcal{E}_\omega(M(\delta)) \cap \big(S_{0} \otimes \mathcal{L}(\mathcal{H}_{B})\big) = \{0\}.
\end{equation}

Next, for $\delta \in (0, \delta_{2})$, the commutant $\{M(\delta)\}^{\prime}$ is spanned by the $d_{A} d_{B}$ eigenprojectors $P_{i, j}(\delta) \coloneq |\psi_{i, j}(\delta)\rangle\langle\psi_{i, j}(\delta)|$. Consider the continuous family of linear maps $\Phi_\delta : \mathbb{C}^{d_{A} d_{B}} \to S_{0}^{\perp} \otimes \mathcal{L}(\mathcal{H}_{B})$ defined by
\begin{equation}
    \Phi_\delta(c) \coloneq (P_{S_{0}^{\perp}} \otimes \mathcal{I}_{B})\!\left(\sum_{i, j} c_{i, j} P_{i, j}(\delta)\right).
\end{equation}
At $\delta = 0$, $c \in \ker(\Phi_{0})$ if and only if $X \coloneq \sum_{i=0}^{d_{A} - 1} |i\rangle\langle i|_{A} \otimes D_{i} \in S_{0} \otimes \mathcal{L}(\mathcal{H}_{B})$, where $D_{i} \coloneq \sum_{j=0}^{d_{B} - 1} c_{i, j} |v_{i, j}\rangle\langle v_{i, j}|_{B}$ lies in the abelian subalgebra $\mathcal{A}_{i} \coloneq \operatorname{span}\{|v_{i, j}\rangle\langle v_{i, j}|_{B}\}$. Since $S_{0} \cap \mathcal{D}_{A}^{\mathrm{diag}} = \operatorname{span}\{\mathbb{I}_{A}, M_{0}\}$, $X \in S_{0} \otimes \mathcal{L}(\mathcal{H}_{B})$ holds if and only if there exist $F_{0}, F_{1} \in \mathcal{L}(\mathcal{H}_{B})$ such that
\begin{equation}
    D_{i} = F_{0} + a_{i} F_{1} \in \mathcal{A}_{i} \qquad \text{for all } i \in \{0, \dots, d_{A} - 1\}.
\end{equation}
\begin{itemize}
    \item If $(d_{A}, d_{B}) = (3, 2)$: write $F_{0} = c_{0} \mathbb{1}_{2} + \vec{u} \cdot \vec{\sigma}$ and $F_{1} = c_{1} \mathbb{1}_{2} + \vec{v} \cdot \vec{\sigma}$ with $c_{0}, c_{1} \in \mathbb{C}$ and $\vec{u}, \vec{v} \in \mathbb{C}^{3}$. Membership in $\mathcal{A}_{0} = \operatorname{span}\{\mathbb{1}_{2}, \sigma_{z}\}$, $\mathcal{A}_{1} = \operatorname{span}\{\mathbb{1}_{2}, \sigma_{x}\}$, and $\mathcal{A}_{2} = \operatorname{span}\{\mathbb{1}_{2}, \sigma_{y}\}$ imposes $u_{x} + a_{0} v_{x} = u_{x} + a_{2} v_{x} = 0$, $u_{y} + a_{0} v_{y} = u_{y} + a_{1} v_{y} = 0$, and $u_{z} + a_{1} v_{z} = u_{z} + a_{2} v_{z} = 0$. Since $a_{0}, a_{1}, a_{2}$ are distinct, $\vec{u} = \vec{v} = \vec{0}$, so $F_{0}, F_{1} \in \mathbb{C}\mathbb{1}_{2}$.
    \item If $d_{A} \geq 4$: since $\mathcal{A}_{0} = \mathcal{A}_{2} = \mathcal{A}_{Z}$ (matrices diagonal in $\{|j\rangle_{B}\}$) and $a_{0} \neq a_{2}$, both $F_{0} + a_{0} F_{1}$ and $F_{0} + a_{2} F_{1}$ lie in $\mathcal{A}_{Z}$, forcing $F_{0}, F_{1} \in \mathcal{A}_{Z}$. Likewise, $\mathcal{A}_{1} = \mathcal{A}_{3} = \mathcal{A}_{X}$ (matrices diagonal in the discrete Fourier basis, which commute with the cyclic shift $|r\rangle_{B} \mapsto |r + 1 \bmod d_{B}\rangle_{B}$) and $a_{1} \neq a_{3}$ force $F_{0}, F_{1} \in \mathcal{A}_{X}$. Since $\mathcal{A}_{Z} \cap \mathcal{A}_{X} = \mathbb{C}\mathbb{1}_{B}$, we conclude $F_{0}, F_{1} \in \mathbb{C}\mathbb{1}_{B}$.
\end{itemize}
Therefore $\dim \ker(\Phi_{0}) = 2$, i.e., $\operatorname{rank}(\Phi_{0}) = d_{A} d_{B} - 2$. By lower semicontinuity of matrix rank, there exists $\delta_{\ast} \in (0, \delta_{2}]$ such that $\operatorname{rank}(\Phi_\delta) \geq d_{A} d_{B} - 2$ (hence $\dim \ker(\Phi_\delta) \leq 2$) for all $\delta \in (0, \delta_{\ast})$. Since $\mathbb{1}$ and $M(\delta)$ are two linearly independent elements of $\{M(\delta)\}^{\prime} \cap (S_{0} \otimes \mathcal{L}(\mathcal{H}_{B}))$, equality holds:
\begin{equation}\label{eq:comm_S0}
    \{M(\delta)\}^{\prime} \cap \big(S_{0} \otimes \mathcal{L}(\mathcal{H}_{B})\big) = \operatorname{span}_{\mathbb{C}}\{\mathbb{I}, M(\delta)\} \qquad \forall \delta \in (0, \delta_{\ast}).
\end{equation}

Now we finally transfer our results from $M(\delta)$ to the witness Hamiltonian $H_{0}(\delta, \varepsilon) = \varepsilon  M(\delta) / \beta$ for small $\varepsilon > 0$. Fix $\delta \in (0, \delta_{\ast})$ and abbreviate $M \coloneq M(\delta)$. For $H_{0}(\varepsilon) \coloneq \varepsilon M / \beta$, because $\varepsilon/\beta \in \mathbb{R} \setminus \{0\}$, items~4 and~5 from above immediately implies that $H_{0}(\varepsilon)$ satisfies all setup assumptions and possesses no nontrivial locally conserved quantities on $A$. Furthermore, $-\beta H_{0}(\varepsilon) = -\varepsilon M$ is independent of the sign of $\beta \in \mathbb{R} \setminus \{0\}$, so the following argument applies identically to both positive and negative inverse temperatures. Expand the unnormalized Gibbs operator $R(\varepsilon) \coloneq e^{-\beta H_{0}(\varepsilon)} = e^{-\varepsilon M}$ in the basis $\{\mathbb{1}_{B}, B_{1}, \dots, B_{d_{B}^{2} - 1}\}$ of $\mathcal{L}(\mathcal{H}_{B})$:
\begin{equation}
    R(\varepsilon) = A_{0}(\varepsilon) \otimes \mathbb{1}_{B} + \sum_{\alpha=1}^{d_{B}^{2} - 1} A_\alpha(\varepsilon) \otimes B_\alpha,
\end{equation}
where
\begin{equation}
    A_{0}(\varepsilon) = \frac{1}{d_{B}}\operatorname{tr}_{B}(e^{-\varepsilon M}) = \mathbb{1}_{A} - \varepsilon M_{0} + O(\varepsilon^{2}), \qquad A_\alpha(\varepsilon) = \operatorname{tr}_{B}\!\big[(\mathbb{1}_{A} \otimes B_\alpha) e^{-\varepsilon M}\big] = -\varepsilon \delta M_\alpha + O(\varepsilon^{2}).
\end{equation}
Thus $V_{A}(\varepsilon) = \operatorname{span}_{\mathbb{C}}\{A_{0}(\varepsilon), A_{1}(\varepsilon), \dots, A_{d_{B}^{2} - 1}(\varepsilon)\}$ has dimension at most $d_{B}^{2}$. Define the smooth operator families $w_{0}(\varepsilon) \coloneq \varepsilon^{-1}[\mathbb{1}_{A} - A_{0}(\varepsilon)]$ and $v_{\alpha}(\varepsilon) \coloneq -(\varepsilon \delta)^{-1} A_\alpha(\varepsilon)$ ($1 \leq \alpha \leq d_{B}^{2} - 1$), and set
\begin{equation}
    S(\varepsilon) \coloneq V_{A}(\varepsilon) + \mathbb{C}\mathbb{1}_{A} = \operatorname{span}_{\mathbb{C}}\{\mathbb{1}_{A}, w_{0}(\varepsilon), v_{1}(\varepsilon), \dots, v_{d_{B}^{2} - 1}(\varepsilon)\}.
\end{equation}
At $\varepsilon = 0$, these $d_{B}^{2} + 1$ generators evaluate to $\{\mathbb{1}_{A}, M_{0}, M_{1}, \dots, M_{d_{B}^{2} - 1}\}$, which form a basis of $S_{0}$ of dimension $d_{B}^{2} + 1$ (item 1 above). By continuity of their Gram matrix at $\varepsilon = 0$, for all sufficiently small $\varepsilon > 0$ these $d_{B}^{2} + 1$ vectors remain linearly independent, which simultaneously yields:
\begin{enumerate}
    \item[(i)] $\dim [S(\varepsilon)] = d_{B}^{2} + 1$. Since $\dim [V_{A}(\varepsilon)] \leq d_{B}^{2}$ and $S(\varepsilon) = V_{A}(\varepsilon) + \mathbb{C}\mathbb{1}_{A}$, this forces both $r_{AB}[\rho^{\mathrm{th}}(\varepsilon)] = \dim [V_{A}(\varepsilon)] = d_{B}^{2}$ and $\mathbb{1}_{A} \notin V_{A}(\varepsilon)$. Consequently, $W_{A}(\varepsilon)$ is well-defined and satisfies $W_{A}(\varepsilon)^\perp = S(\varepsilon)$.
    \item[(ii)] The orthogonal projector $P_{S^{\perp}(\varepsilon)}$ converges continuously to $P_{S_{0}^{\perp}}$ as $\varepsilon \to 0^{+}$.
\end{enumerate}

Finally, since $H_{0}(\varepsilon) = \varepsilon M / \beta$, the commutant $\{H_{0}(\varepsilon)\}^{\prime} = \{M\}^{\prime}$ and the family of nonzero-frequency eigenspaces $\mathcal{E}_{\frac{\varepsilon}{\beta}\omega}(H_{0}(\varepsilon)) = \mathcal{E}_\omega(M)$ are independent of $\varepsilon > 0$. Applying lower semicontinuity of matrix rank to the continuous maps $\varepsilon \mapsto (P_{S^{\perp}(\varepsilon)} \otimes \mathcal{I}_{B})|_U$ for $U = \{M\}^{\prime}$ and for each of the finitely many spaces $U = \mathcal{E}_\omega(M)$ ($\omega \neq 0$), Eqs.~\eqref{eq:bohr_S0} and~\eqref{eq:comm_S0} guarantee the existence of $\varepsilon_{\ast}(\delta) > 0$ such that for all $\varepsilon \in (0, \varepsilon_{\ast}(\delta))$:
\begin{equation}
    \dim\!\Big(\{H_{0}(\varepsilon)\}^{\prime} \cap \big(S(\varepsilon) \otimes \mathcal{L}(\mathcal{H}_{B})\big)\Big) \le 2, \qquad \mathcal{E}_{\omega^{\prime}}(H_{0}(\varepsilon)) \cap \big(S(\varepsilon) \otimes \mathcal{L}(\mathcal{H}_{B})\big) = \{0\} \quad (\omega^{\prime} \neq 0).
\end{equation}
Because $\rho^{\mathrm{th}}(\varepsilon)$ and $\mathbb{1}$ are linearly independent elements of $\{H_{0}(\varepsilon)\}^{\prime} \cap (S(\varepsilon) \otimes \mathcal{L}(\mathcal{H}_{B}))$, equality holds in~\eqref{eqa:cond_comm}, and~\eqref{eqa:cond_bohr} holds as well.

\end{document}